\documentclass[11pt,a4paper]{article}

\UseRawInputEncoding
\usepackage[T1]{fontenc}
\usepackage{lmodern}
\usepackage[english]{babel}
\usepackage[margin=2.5cm]{geometry}

\usepackage{amsmath,amssymb,amsthm}
\usepackage{mathtools}
\usepackage{bm}
\allowdisplaybreaks[1]
\usepackage{graphicx}
\usepackage{booktabs}
\usepackage{array}
\usepackage{makecell}
\usepackage{xcolor}

\graphicspath{{./}}

\usepackage{tikz}
\usepackage{pgfplots}
\pgfplotsset{compat=1.18}
\usetikzlibrary{
	calc,
	positioning,
	shadows,
	shadows.blur,
	shapes.geometric,
	shapes.misc,
	arrows.meta,
	decorations.pathreplacing,
	decorations.pathmorphing,
	backgrounds
}

\newcommand{\safeincludegraphics}[2][]{%
	\IfFileExists{#2}{%
		\includegraphics[#1]{#2}%
	}{%
		\fbox{%
			\parbox[c][0.08\textheight][c]{0.88\linewidth}{%
				\centering\footnotesize
				External figure not available in this compilation environment.\\[2pt]
				\texttt{\detokenize{#2}}%
			}%
		}%
	}%
}
\newtheorem{proposition}{Proposition}
\newtheorem{definition}{Definition}

\begin{document}
	
	\title{\textbf{Dynamical equivalence and universality in sample-space reducing processes: 
			the canonical representation of stationary distributions}}
	
	\author{Jesus A. Benavides-Guevara, Evaldo M. F. Curado and Diego Noguera  \\[6pt]
		\normalsize Centro Brasileiro de Pesquisas F\'isicas, \\
		\normalsize Rua Xavier Sigaud 150, 22290-180, Rio de Janeiro, Brazil}
	
	
	\date{}
	
	\maketitle
	
	\begin{abstract}
		\noindent
		Sample-space reducing (SSR) processes describe systems whose accessible state space contracts as they evolve, providing a unified generative mechanism for robust statistical laws in complex relaxation systems. In the noisy formalism of Corominas-Murtra, Thurner, Hanel and collaborators, the stationary distribution is determined by two ingredients: a prior measure $q(x)$ encoding the probability of phase-space states, and a driving function $\lambda(x)$ that locally controls the relaxation rate. This work addresses three independent issues of the formalism. First, the inverse problem is solved analytically in the discrete regime, yielding the driving rate $\lambda_k$ of state $k$ required to generate any prescribed distribution. Second, $q$-exponential distributions with Tsallis $q$ index are shown to emerge naturally in the so-called non-weak coupling regime. Third, a principle of dynamical equivalence is established: for any SSR system $\{q(x), \lambda(x)\}$ there exists a unique driving function $\lambda_0(x)$ such that the canonical system $\{q_0, \lambda_0(x)\}$, defined over a uniform prior $q_0 = 1/N$, generates the same stationary distribution; the transformation is obtained in closed form and admits a factorization $\lambda(x) = K(x).M(\lambda_0(x), x)$ separating the geometric kernel $K(x)$ from the dynamical modulation $M(x)$. Complementarily, a nonparametric reconstruction methodology based on kernel density estimation recovers the underlying dynamics $\lambda_0(x)$ directly from observational data. Monte Carlo simulations with up to $10^7$ restarts validate the analytical predictions across multiple distributional families and system sizes ranging from $N = 10^2$ to $N = 10^3$.

\vspace{1cm}

	\end{abstract}
	
	\section{Statistical laws from the contraction of phase space}
	\label{sec:intro}
	
	The ubiquity of power laws, stretched-exponentials, $q$-exponentials and heavy-tailed distributions in complex systems - from word frequencies in natural language~\cite{Zipf1932, newman}, to earthquake magnitudes \cite{Gutemberg1944, bak, Rapisarda_etal2003, Ugur_etal2012},   
	to economics \cite{Pareto1896,Chakrabarti_etal2013,CalvelliCurado2023},  
	 to relaxation in disordered materials and other systems \cite{Ngai2011} - has long motivated the search for universal generative mechanisms.
	Some classical paradigms dominate the landscape.
	For example, the cumulative advantage, introduced by Yule~\cite{yule} and later formalized by Simon~\cite{simon}, generates scaling through a ``rich-get-richer'' feedback in growing networks.
	Self-organized criticality (SOC), proposed by Bak, Tang, and Wiesenfeld~\cite{bak}, produces power-law avalanche statistics as the system spontaneously evolves toward a critical state.
	Both frameworks, however, rely on dynamical rules associated with growth or with a specific critical tuning, and neither provides a single explanation for the diversity of distributional forms observed empirically.
	
	An alternative perspective, rooted not in growth but in \emph{relaxation}, has emerged over the past decade.
	Sample-space reducing (SSR) processes, formalized by Corominas-Murtra, Hanel, and Thurner~\cite{corominas1,corominas2}, describe systems whose accessible state space contracts 
	as the process evolves, like a particle descending a staircase with no possibility of going back.
	The defining restriction is unidirectional: from a state $s$, the system can only transition to states $s'<s$, so that the volume of accessible states decreases monotonically.
	A remarkable result of this framework is that pure SSR dynamics - independently of the microscopic weights of the prior measure $q(x)$ - inevitably yields Zipf's law $p(k)\sim 1/k$~\cite{corominas2}.
	This robustness extends beyond the power-law case: when the deterministic contraction competes with stochastic excitations (``noise'') that could reinject the system into higher states, the full spectrum of scaling exponents becomes accessible~\cite{corominas3}.
	Within this noisy SSR framework, the stationary distribution is determined by two ingredients: a prior measure $q(x)$ (or 
	$q_k$ for a discrete number of states) that encodes the baseline accessibility of states, and a driving function $\lambda(x)\in[0,1]$ 
	(or $\lambda_k$ for a discrete number of  states) 
	 that sets the local balance between relaxation and noise~\cite{corominas4}.
	The direct problem - predicting $p(x)$ given $\{q(x),\lambda(x)\}$ - was solved exactly in Ref.~\cite{corominas4}, and the inverse problem - recovering $\lambda(x)$ from an observed distribution $p(x)$ with known $q(x)$ - was addressed  for the continuous regime.

	As any important work, the standard formulation of noisy SSR presents some open 
	questions and we will discuss here about three of them, that will be addressed 
	independently. 
	
	\noindent
	(i)\emph{The discrete inverse problem.}
	Reconstructing $\lambda$ from the observed statistics is essential for any empirical application of the formalism; however, the analytical derivation of this transformation has only been formalized in the continuous regime. Its discrete counterpart - indispensable for finite-state systems such as networks, linguistic corpora, or hierarchical catalogs - remains open.
	
	\noindent
	(ii) \emph{Connection with Tsallis statistics.}
	The $\mathfrak{q}$-exponential distributions of nonextensive statistics~\cite{tsallis}   (we will use 
	hereafter a gothic letter for $q$, in order to avoid confusion with the prior distribution $q(x)$) frequently appear as stationary states of complex systems, and their heavy-tailed character brings them close to the natural regime of SSR. 
	Nevertheless, the connection between SSR dynamics and the $\mathfrak{q}$-exponential family has not been made explicit: what concrete dynamical condition on $(\lambda(x),q(x))$ gives rise to $\mathfrak{q}$-exponentials, and how does it relate to the Tsallis index $\mathfrak{q}$?

	\noindent
	(iii) \emph{Parsimony of the formalism.}
	Two systems with distinct prior measures $q_1(x),q_2(x)$ can, through a suitable choice of $\lambda_1(x),\lambda_2(x)$, produce the same stationary distribution $p(x)$? 
	Does the structural complexity encoded in $q(x)$ therefore constitute an irreducible feature of the system, or can it be systematically absorbed into an effective dynamics over a simpler canonical space?

	The present article addresses these three questions.
	First, a closed-form analytical formula $\lambda_k=(g(k{-}1)/q_k)(e^{\Delta\ln q_{k-1}-\Delta\ln p_{k-1}}-1)$ is derived for the discrete inverse problem, valid for any prior measure, and is applied to three paradigmatic families (scaled Bernoulli, geometric, and Zipf).
	Second, it is demonstrated that $\mathfrak{q}$-exponential distributions with Tsallis index $\mathfrak{q}$ 
	emerge naturally in the non-weak coupling regime, 
	which is formally defined in 
	Sec.~\ref{subsubsec:acoplamiento_def}.  
	Third, a principle of dynamical equivalence is formalized, establishing the existence of a canonical representation $\{q_0,\lambda_0(x)\}$ with uniform prior measure $q_0=1/N$ 
	for any SSR system $\{q(x),\lambda(x)\}$.
	Complementarily, a nonparametric reconstruction methodology based on kernel density estimation is developed, which allows the underlying dynamics $\lambda_0(x)$ to be inferred directly from observational data.
	
	The article is organized as follows.
	Section~\ref{sec:dynamics} formalizes the SSR dynamics in both regimes (discrete and continuous), incrementally introducing pure SSR first and then its noisy version, and derives the corresponding stationary solutions.
	Section~\ref{sec:inverse} solves the inverse problem with emphasis on the discrete case. 
	Section~\ref{subsec:tsallis} establishes the emergence of $q$-exponentials in the non-weak coupling regime.
	Section~\ref{sec:equivalence} formalizes the principle of dynamical equivalence and derives the factorization $\lambda=\mathcal{K}\cdot\mathcal{M}$.
	Section~\ref{sec:reconstruction} develops the nonparametric reconstruction methodology.
	Section~\ref{sec:outlook} concludes with a discussion of implications and open directions.
	
	\section{Stochastic dynamics with contracting sample spaces}
	\label{sec:dynamics}
	
	The theoretical development is built incrementally in four stages.
	First, the state space is defined and the distinction between the dynamical zone and the capture zone is established  - with emphasis on the fact that this partition operates differently in the continuous and discrete regimes - which will be central throughout the formalism (Sec.~\ref{subsec:espacio}).
	Second, the pure SSR dynamics, without noise, is formulated and its stationary distribution derived; in particular, it is shown that this pure dynamics inevitably collapses to Zipf's law for a broad class of priors $q(x)$ (Sec.~\ref{subsec:ssr_puro}).
	Third, noise is incorporated as the mechanism required to access the full spectrum of stationary distributions, and the general solution is obtained in closed form (Sec.~\ref{subsec:ssr_ruido}).
	Finally, the canonical system, with uniform prior measure ($q_0 = 1/N$), is defined as 
	one important object 
	of the manuscript  
	and the distinction between the weak- and strong-coupling regimes is formally introduced (Sec.~\ref{subsec:canonico_y_acoplamiento}).
	At each stage, the treatment unifies the discrete and continuous regimes in parallel.
	
	\subsection{State space, capture zone, and prior measure}
	\label{subsec:espacio}
	
	Consider a system whose state evolves within a bounded domain of size $N$.
	The \emph{sample space} $\Omega_N$ is defined according to the nature of the state variable:
	\begin{equation}
		\Omega_N :=
		\begin{cases}
			\{k \in \mathbb{N} \mid 1 \le k \le N\}
			& \text{discrete case,} \\[4pt]
			\{x \in \mathbb{R} \mid 0 < x \le N\}
			& \text{continuous case.}
		\end{cases}
		\label{eq:omega}
	\end{equation}
	
	\noindent
	\emph{Capture zone and transient zone.}
	An essential physical ingredient of the SSR formalism is the existence of an \emph{absorbing zone} where the relaxation dynamics halts and the cycle restarts: without such a zone, the noisy process would asymptotically collapse onto the prior measure without developing a structure of its own.
	The concrete form of this partition, however, depends on the nature of the state space:
	
	\begin{itemize}
		\item \emph{Discrete regime.}
		The capture zone reduces to the \emph{ground state} $k=1$, which acts as the unique absorbing point; the transient zone is the set $\{2,3,\dots,N\}$, where the process evolves actively.
		In this case the partition is pointwise: it requires neither the introduction of an additional boundary nor a piecewise structure of the prior.
		
		\item \emph{Continuous regime.}
		The non-countable nature of the domain forces the distinction of an absorbing subinterval of finite length.
		By convention, the unit characteristic scale is adopted, fixing the subinterval $(0,1]$ as the \emph{capture zone} and the subinterval $(1,N]$ as the \emph{transient zone}.
		As will be shown, this partition induces a \emph{piecewise} stationary solution with no analog in the discrete case.
	\end{itemize}
	
	In both regimes, the partition plays a crucial role in the principle of dynamical equivalence of Sec.~\ref{sec:equivalence}; however, it is only in the continuous regime that it translates into a piecewise definition of the prior and its cumulative distribution.

	\noindent
	The \emph{prior} (or \emph{prior measure}) $q(x)$ (or $q_k$) assigns intrinsic weights to the states, independently of the current position of the system.
	It is specified by a mass function $q_k$ (discrete case) or a density $q(x)$ (continuous case), normalized over $\Omega_N$:
	\begin{equation}
		\sum_{k=1}^{N} q_k = 1, \qquad
		\int_0^N q(x)\,dx = 1.
		\label{eq:normalizacion_q}
	\end{equation}
	The \emph{cumulative distribution function} (CDF) of the prior, denoted $g$, is defined as
	\begin{equation}
		g(k) = \sum_{i=1}^{k} q_i, \qquad
		g(x) = \int_0^x q(z)\,dz,
		\label{eq:g_def}
	\end{equation}
	with $g(N) = 1$ in both cases.
	This function plays a central role in the formalism, as it determines the normalization of the transition probabilities within the accessible subspace.\\
	
	In the discrete regime no additional specification is required: $q_k$ can be defined directly on $\{1,\dots,N\}$ without distinguishing subregions.
	In the continuous regime, by contrast, the partition $(0,1]\cup(1,N]$ motivates a piecewise definition of the prior.
	For a differentiable function $f:(1,N]\to\mathbb{R}^+$, the prior is defined as
	\begin{equation}\label{eq:prior_q}
		q(x) :=
		\begin{cases}
			f(1) & x \in (0,1] \quad \text{(capture zone)}, \\
			f(x) & x \in (1,N] \quad \text{(transient zone)}.
		\end{cases}
	\end{equation}
	The constant value $f(1)$ in the capture zone encodes the absence of dynamical structure in that region.
	The corresponding CDF is
	\begin{equation}\label{eq:cdf_g}
		g(x) =
		\begin{cases}
			x \cdot f(1) & x \in (0,1], \\[4pt]
			f(1) + \displaystyle\int_1^x f(z)\,dz & x \in (1,N],
		\end{cases}
	\end{equation}
	which is continuous at $x=1$ (both branches evaluate to $f(1)$) and strictly increasing, since $g'(x)=q(x)>0$.

	\subsection{Pure SSR: unidirectional contraction and the emergence of Zipf}
	\label{subsec:ssr_puro}
	
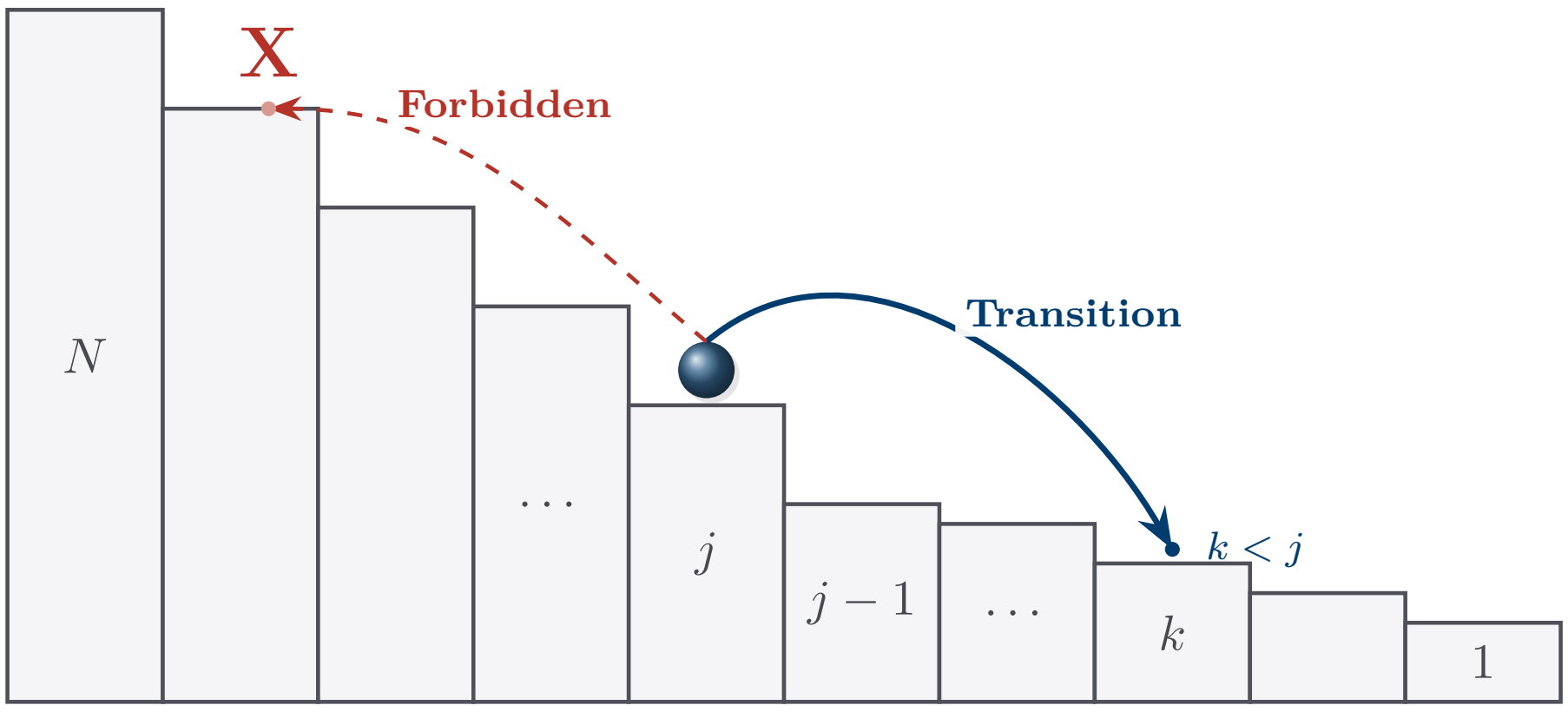
\begin{figure}[!t]
		\centering
		\definecolor{corpblue}{RGB}{0, 60, 110}
		\definecolor{brickred}{RGB}{180, 50, 40}
		\definecolor{warmgray}{RGB}{80, 80, 90}
		\definecolor{lightgrayfill}{RGB}{245, 245, 247}
		\resizebox{0.75\textwidth}{!}{%
			\begin{tikzpicture}[>=Stealth]
				\tikzset{
					ball/.style={ball color=corpblue!80, circle, radius=0.2, drop shadow={opacity=0.2, shadow xshift=1pt, shadow yshift=-1pt}},
					stair/.style={draw=warmgray, thick, fill=lightgrayfill},
					arrow allowed/.style={->, line width=1.2pt, corpblue},
					arrow forbidden/.style={->, thick, dashed, brickred},
					state label/.style={font=\small\sffamily, text=warmgray!90!black},
					highlight/.style={fill=white, fill opacity=0.95, text opacity=1, inner sep=2pt, font=\scriptsize\bfseries, rounded corners=1pt, text=#1}
				}
				\def\cw{1.1}
				\def\uh{0.7}
				\foreach [count=\xi] \hgt/\lbl in {
					7/N, 6/{}, 5/{}, 4/{\dots},
					3/j, 2/{j-1}, 1.8/{\dots},
					1.4/k, 1.1/{}, 0.8/1}{
					\pgfmathsetmacro{\x}{(\xi-1)*\cw}
					\draw[stair] (\x,0) rectangle ++(\cw,\hgt*\uh);
					\ifx\lbl\empty\else
					\node[state label] at (\x+0.5*\cw, 0.5*\hgt*\uh) {$\lbl$};
					\fi
					\ifnum\xi=2 \coordinate (Dest_Bad) at (\x+0.5*\cw, \hgt*\uh); \fi
					\ifnum\xi=5 \coordinate (Origin_j) at (\x+0.5*\cw, \hgt*\uh); \fi
					\ifnum\xi=8 \coordinate (Dest_k) at (\x+0.5*\cw, \hgt*\uh); \fi
				}
				\coordinate (BallCenter) at ($(Origin_j)+(0, 0.25)$);
				\coordinate (BallTop) at ($(Origin_j)+(0, 0.45)$);
				\shade[ball] (BallCenter) circle (0.2);
				\draw[arrow allowed] (BallTop) to [out=40, in=120]
				node[midway, above right=-2pt, highlight=corpblue] {Transition}
				($(Dest_k)+(0,0.1)$);
				\fill[corpblue] ($(Dest_k)+(0,0.1)$) circle (1.5pt)
				node[right=3pt, font=\scriptsize\bfseries, text=corpblue] {$k < j$};
				\draw[arrow forbidden] (BallTop) to [out=140, in=0]
				node[midway, above=10pt, highlight=brickred] {Forbidden}
				($(Dest_Bad)+(0.2,0)$);
				\node[brickred, font=\bfseries\Large] at ($(Dest_Bad)+(0.2, 0.4)$) {X};
				\fill[brickred!50] ($(Dest_Bad)+(0.2,0)$) circle (1.5pt);
			\end{tikzpicture}
		}
		\caption{Discrete SSR dynamics (case $s=j$, $s'=k$ in Eq.~\eqref{eq:subespacio_accesible}). From state $j$, the system can only transition to lower states $k<j$; returning to higher states is forbidden. Upon reaching $k=1$, the process restarts.}
		\label{fig:ssr_discreto}
	\end{figure}

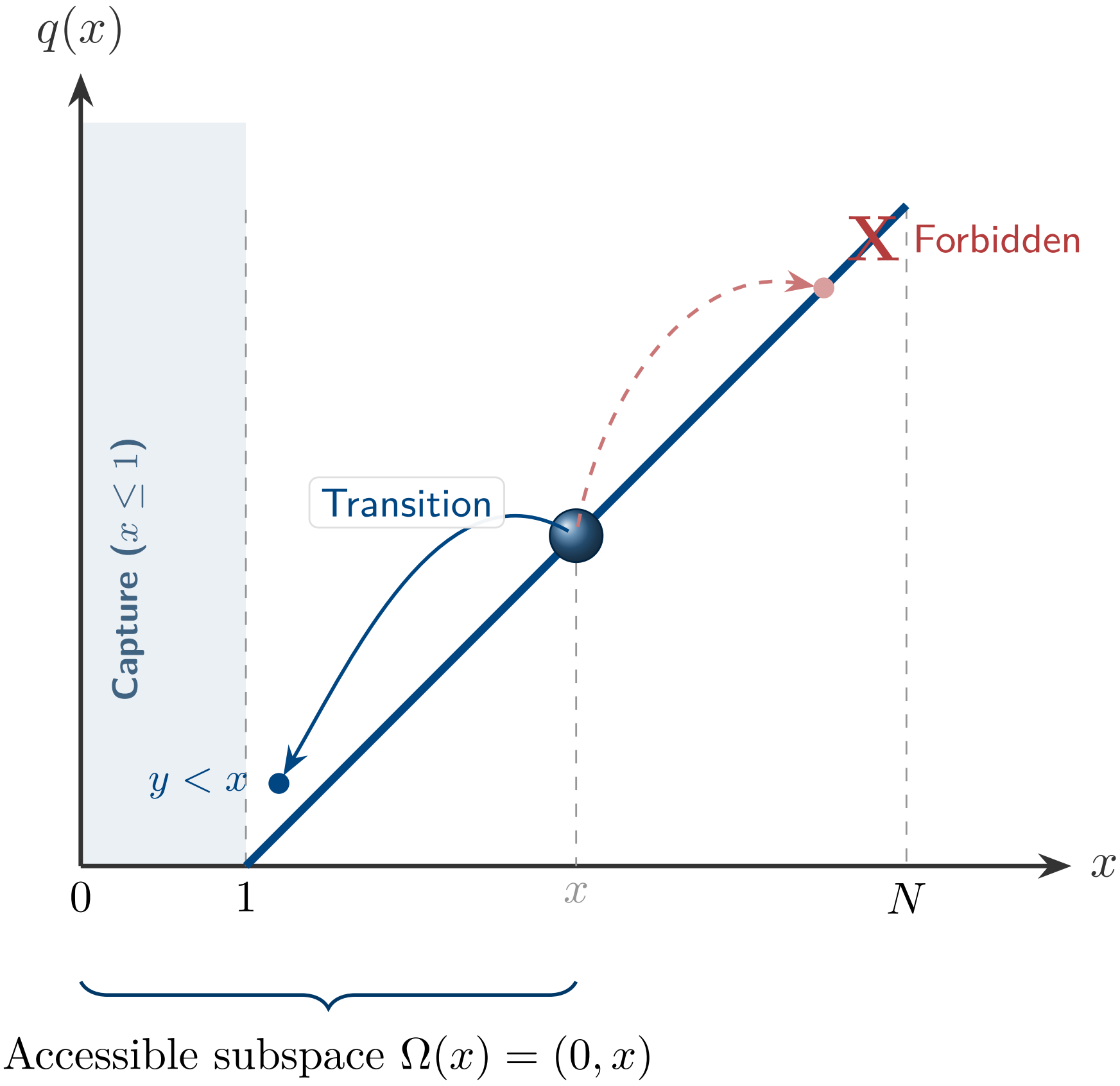
\begin{figure}[!t]
		\centering
		\definecolor{mainblue}{RGB}{0, 70, 130}
		\definecolor{forbiddenred}{RGB}{180, 60, 60}
		\definecolor{guidegray}{RGB}{150, 150, 150}
		\definecolor{captureshade}{RGB}{235, 240, 245}
		\resizebox{0.75\textwidth}{!}{%
			\begin{tikzpicture}[scale=1.3, >=Stealth]
				\tikzset{
					axis/.style={->, line width=1pt, color=black!80},
					ramp line/.style={line width=1.8pt, mainblue},
					guide line/.style={dashed, thin, guidegray},
					highlight/.style={fill=white, fill opacity=0.95, text opacity=1,
						inner sep=2.5pt, font=\footnotesize\sffamily,
						rounded corners=2pt, draw=guidegray!30, thin},
					ball/.style={ball color=mainblue!80, circle, radius=0.16,
						draw=mainblue!50!black, thin},
					arrow allowed/.style={->, thick, mainblue,
						shorten >=2pt, shorten <=2pt},
					arrow forbidden/.style={->, dashed, thick, forbiddenred!70,
						shorten >=2pt, shorten <=2pt}
				}
				\coordinate (O) at (0,0);
				\coordinate (X_axis_end) at (6,0);
				\coordinate (Y_axis_end) at (0,4.8);
				\coordinate (One) at (1,0);
				\coordinate (N) at (5,4);
				\coordinate (N_proj) at (5,0);
				\coordinate (x_pos) at (3,2);
				\coordinate (x_proj) at (3,0);
				\coordinate (y_dest) at (1.2, 0.5);
				\coordinate (z_dest) at (4.5, 3.5);
				\begin{scope}[on background layer]
					\fill[captureshade] (0,0) rectangle (1, 4.5);
				\end{scope}
				\node[font=\scriptsize\bfseries\sffamily,
				color=mainblue!50!gray, anchor=south, rotate=90]
				at (0.5, 1.8) {Capture ($x \le 1$)};
				\draw[axis] (O) -- (X_axis_end) node[right] {$x$};
				\draw[axis] (O) -- (Y_axis_end) node[above] {$q(x)$};
				\draw[guide line] (One) -- (1,4);
				\draw[guide line] (N) -- (N_proj);
				\draw[guide line] (x_pos) -- (x_proj)
				node[below, font=\small] {$x$};
				\node[below, font=\small] at (0,0) {$0$};
				\node[below, font=\small] at (1,0) {$1$};
				\node[below, font=\small] at (N_proj) {$N$};
				\draw[ramp line] (One) -- (N);
				\draw[decoration={brace, mirror, amplitude=6pt},
				decorate, thick, color=mainblue!80!black]
				(0, -0.7) -- (3, -0.7)
				node[midway, below=8pt, font=\small, color=black]
				{Accessible subspace $\Omega(x)=(0,x)$};
				\shade[ball] (x_pos) circle (0.16);
				\draw[arrow allowed] (x_pos)
				to [out=150, in=60]
				node[midway, above=12pt, highlight, text=mainblue]
				{Transition}
				(y_dest);
				\fill[mainblue] (y_dest) circle (1.8pt);
				\node[left=3pt, font=\footnotesize\sffamily,
				color=mainblue, anchor=east] at (y_dest) {$y < x$};
				\draw[arrow forbidden] (x_pos)
				to [out=80, in=170]
				(z_dest);
				\fill[forbiddenred!50] (z_dest) circle (1.8pt);
				\node[forbiddenred, font=\bfseries\Large,
				anchor=center] at ($(z_dest)+(0.3, 0.3)$) {X};
				\node[font=\footnotesize\sffamily, forbiddenred,
				right=5pt] at ($(z_dest)+(0.3, 0.3)$)
				{Forbidden};
			\end{tikzpicture}
		}
		\caption{Continuous SSR process (case $s=x$, $s'=y$ in Eq.~\eqref{eq:subespacio_accesible}).
			From position $x$, the particle can only transition to the subspace $\Omega(x)=(0,x)$; any ascent is forbidden.
			The shaded region $(0,1]$ is the capture zone.}
		\label{fig:ssr_continuo}
	\end{figure}

	The treatment begins with the simplest case: pure SSR, without a noise component.
	The defining property is the \emph{unidirectional contraction} of the accessible space: from a state $s \in \Omega_N$, the set of possible future states is strictly restricted to
	\begin{equation}
		\Omega(s) = \{s' \in \Omega_N \mid s' < s\}.
		\label{eq:subespacio_accesible}
	\end{equation}
	In the discrete regime, the notation $s=j$ (source state) and $s'=k$ (target state) is used to emphasize the integer character of the variables; in the continuous regime, $s=x$ and $s'=y$.
	The transition probability is constructed by restricting and renormalizing the prior measure $q(x)$ over this subspace:
	\begin{equation}
		P(s'|s) = \frac{q(s')}{g(s)}\,\mathbf{1}_{s'<s}\,,
		\label{eq:ssr_transition}
	\end{equation}
	where $\mathbf{1}_{s'<s}$ is the indicator function.
	Intuitively, the system behaves like a particle on a staircase that can only descend: from step $j$, it jumps to a lower step $k<j$ with probability proportional to $q_k$, while any ascent is forbidden.
	Figure~\ref{fig:ssr_discreto} illustrates this dynamics in the discrete regime; Figure~\ref{fig:ssr_continuo} presents the continuous version.
	
	A crucial feature of the process is its finiteness: the particle inevitably reaches the ground state ($k=1$ in the discrete case; $x\le 1$ in the continuous one).
	For a nontrivial stationary distribution to exist, a \emph{cyclic restart condition} is imposed: upon reaching the ground state, the process restarts from a higher state.
	Under this condition, the long-term accumulation of visits converges to a stationary distribution $p$ that satisfies the master equation.
	
	\subsubsection{Stationary solution of pure SSR}
	
	The derivation of the stationary distribution of pure SSR admits a unified treatment in both regimes.
	The central results are presented here; the details can be found in Appendix~\ref{app:puros}. \\
	
	\noindent
	\emph{Discrete case.}
	The state takes values $k \in \{1,2,\dots,N\}$ and the transition probability from $j$ to $k$ is
	\begin{equation}
		P(k|j) =
		\begin{cases}
			q_k / g(j{-}1) & \text{if } k < j, \\
			0 & \text{if } k \ge j,
		\end{cases}
		\label{eq:trans_discreta}
	\end{equation}
	where $g(j{-}1) = \sum_{i=1}^{j-1} q_i$ normalizes the distribution over the accessible subspace $\Omega(j)=\{1,\dots,j{-}1\}$.
	The master equation 
	\begin{equation}
	\label{eq:master}
	p(k)=\sum_{j=k+1}^{N} P(k|j)\,p(j) \, ,
	\end{equation}
	admits the exact solution
	\begin{equation}
		p(k) = \frac{1}{Z}\,\frac{q_k}{g(k)}, \qquad
		Z = \sum_{k=1}^{N} \frac{q_k}{g(k)} \,\,.
		\label{eq:pure_ssr_disc}
	\end{equation}
	
	\noindent
	\emph{Continuous case.}
	The state takes values $x \in (0,N]$ and the transition probability is $P(y|x) = q(y)/g(x)$ for $0<y<x$, and zero otherwise.
	Differentiating the integral master equation $p(x) = q(x)\int_x^N p(y)/g(y)\,dy$ with respect to $x$ yields the separable ordinary differential equation (ODE)
	\begin{equation}
		\frac{d\ln p(x)}{dx} = \frac{d\ln q(x)}{dx} - \frac{q(x)}{g(x)},
		\label{eq:ode_puro}
	\end{equation}
	whose integration produces the solution analogous to the discrete case:
	\begin{equation}
		p(x) = \frac{1}{Z}\,\frac{q(x)}{g(x)}, \qquad
		Z = \int_0^N \frac{q(y)}{g(y)}\,dy.
		\label{eq:pure_ssr_cont}
	\end{equation}
	
	\subsubsection{Robustness: universal emergence of Zipf's law (pure regime)}
	\label{subsubsec:robustez_zipf}
	
	A remarkable result of Eqs.~\eqref{eq:pure_ssr_disc}--\eqref{eq:pure_ssr_cont} is their universality with respect to the details of the prior $q(x)$: a broad class of priors yields the same asymptotic stationary distribution $p(s)\sim 1/s$, where $s$ denotes the state (discrete or continuous).
	This universality is verified in parallel for both regimes. \\
	
	\noindent
	\emph{Discrete regime.}
	For polynomial priors $q_k\sim k^\alpha$ with $\alpha>-1$, the cumulative grows as $g(k)\sim k^{\alpha+1}/(\alpha+1)$, so that
	\begin{equation}
		p(k)\sim\frac{k^\alpha}{k^{\alpha+1}/(\alpha+1)}\sim k^{-1}.
		\label{eq:zipf_disc}
	\end{equation}
	The system converges to \emph{Zipf's law} $p(k)\sim 1/k$ independently of the exponent $\alpha$: the SSR structure ``erases'' the memory of the prior.
	For exponential priors $q_k\sim e^{\beta k}$, by contrast, $g(k)\sim e^{\beta k}$ and the ratio $q_k/g(k)$ saturates to a constant, yielding a uniform distribution: the SSR mechanism loses its capacity to structure the system. \\
	
	\noindent
	\emph{Continuous regime.}
	The same phenomenon occurs in the continuous case, via Eq.~\eqref{eq:pure_ssr_cont}.
	For polynomial priors $q(x)\sim x^\alpha$ with $\alpha>-1$, the cumulative is $g(x)\sim x^{\alpha+1}/(\alpha+1)$, and therefore
	\begin{equation}
		p(x)\sim\frac{x^\alpha}{x^{\alpha+1}/(\alpha+1)}\sim x^{-1},
		\label{eq:zipf_cont}
	\end{equation}
	which is the continuous analog of Zipf's law, independent of $\alpha$.
	For exponential priors $q(x)\sim e^{\beta x}$, the ratio $q(x)/g(x)$ tends to $\beta$ in the large-$x$ limit, again producing a uniform stationary density.
	The universality of the result is therefore structural ---it depends on the cumulative growing one order faster than the prior--- and not on the particular regime (discrete or continuous).
	
	\noindent
	It is important to emphasize that this Zipf universality \emph{is specific to the pure regime} treated in this section.
	When noise is incorporated (Sec.~\ref{subsec:ssr_ruido}), the exponent of the stationary distribution depends explicitly on $\lambda$, and Zipf's law is recovered only as the limiting case $\lambda\to 1$ uniformly (see Sec.~\ref{subsec:canonico_y_acoplamiento}).
	For a broad intermediate range of $\lambda$, noisy SSR generates the full spectrum of distributional forms that is the focus of the present work.

	\subsection{Noisy SSR: competition between relaxation and excitation}
	\label{subsec:ssr_ruido}
	
	The noisy SSR process models the coexistence of two opposing dynamics: the SSR relaxation that drives the system toward lower states, and a memoryless noise process that reinjects the system into any state of the sample space.
	The description is formally identical in both regimes: at each time step, from a source state $s\in\Omega_N$, the system makes a probabilistic choice controlled by a \emph{driving function} $\lambda(s)\in[0,1]$ ---also called the mixing parameter--- which constitutes the second fundamental ingredient of the model, together with the prior $q(s)$:
	\begin{enumerate}
		\item \emph{With probability $\lambda(s)$}: the system follows the restrictive SSR dynamics ---the next state $s'$ is chosen within the accessible subspace $\Omega(s)=\{s'<s\}$ according to the prior $q(s)$, renormalized by $g(s)$ (or $g(s{-}1)$ in the discrete case).
		\item \emph{With probability $1-\lambda(s)$}: the system follows a memoryless random jump (noise) ---the next state $s'$ is drawn from the full space $\Omega_N$ according to $q(s)$, without any restriction.
	\end{enumerate}
	The notation $\lambda_j$ is used in the discrete regime (with $s=j$) and $\lambda(x)$ in the continuous one (with $s=x$), following the notational convention established in Sec.~\ref{subsec:ssr_puro}.
	
	\noindent
	The extreme values admit a direct physical interpretation, already established in Ref.~\cite{corominas4}:
	\begin{itemize}
		\item $\lambda=1$ recovers the \emph{pure SSR} of Sec.~\ref{subsec:ssr_puro}: deterministic relaxation toward capture, identically valid in both regimes.
		\item $\lambda=0$ corresponds to an \emph{i.i.d.\ process} (memoryless random sampling): the system does not relax and the visits directly follow the prior, $p(k)=q_k$ in the discrete case and $p(x)=q(x)$ in the continuous one.
	\end{itemize}
	The interest of the formalism lies in the intermediate regime $\lambda\in(0,1)$, where the competition between relaxation and noise generates the entire family of nontrivial stationary distributions that are the focus of the present work. \\
	
\begin{figure}[!t]
		\centering
		\definecolor{corpblue}{RGB}{0, 60, 110}
		\definecolor{accentorange}{RGB}{210, 80, 30}
		\definecolor{warmgray}{RGB}{80, 80, 90}
		\definecolor{lightgrayfill}{RGB}{245, 245, 247}
		\tikzset{
			ball/.style={ball color=corpblue!80, circle, radius=0.18, drop shadow={opacity=0.2, shadow xshift=1pt, shadow yshift=-1pt}},
			stair/.style={draw=warmgray, thick, fill=lightgrayfill},
			arrow ssr/.style={->, >=Stealth, line width=1.2pt, corpblue},
			arrow noise/.style={->, >=Stealth, thick, dashed, accentorange},
			highlight ssr/.style={fill=white, fill opacity=0.95, text=corpblue, font=\bfseries\scriptsize, rounded corners=1pt, inner sep=2pt},
			highlight noise/.style={fill=white, fill opacity=0.95, text=accentorange, font=\bfseries\scriptsize, rounded corners=1pt, inner sep=2pt},
			state label/.style={font=\small\sffamily, text=warmgray!80!black}
		}
		\begin{minipage}[b]{0.48\textwidth}
			\centering
			\begin{tikzpicture}[>=Latex]
				\def\uh{0.6}
				\def\xpos{0}
				\foreach [count=\xi] \w/\h/\lbl in {
					0.7/7/N, 0.25/6/{}, 0.35/5.2/{}, 0.6/4.4/{\dots},
					0.9/3.4/j, 0.3/2.6/{\dots}, 0.5/1.8/k, 0.25/1.2/{}, 0.6/0.8/1}{
					\draw[stair] (\xpos,0) rectangle ++(\w,\h*\uh);
					\ifx\lbl\empty\else \node[state label] at (\xpos+0.5*\w, 0.5*\h*\uh) {$\lbl$}; \fi
					\ifnum\xi=2 \coordinate (StepHigh) at (\xpos+0.5*\w, \h*\uh); \fi
					\ifnum\xi=5 \coordinate (TopOrigin) at (\xpos+0.5*\w, \h*\uh); \fi
					\ifnum\xi=7 \coordinate (TopDestSSR) at (\xpos+0.5*\w, \h*\uh); \fi
					\pgfmathsetmacro{\newx}{\xpos+\w}
					\xdef\xpos{\newx}
				}
				\coordinate (BallPos) at ($(TopOrigin)+(0, 0.18)$);
				\coordinate (BallTop) at ($(TopOrigin)+(0, 0.36)$);
				\shade[ball] (BallPos) circle (0.18);
				\draw[arrow ssr] (BallTop) to [out=10, in=110]
				node[midway, right=1pt, xshift=5pt, yshift=2pt, highlight ssr] {SSR ($\lambda$)}
				($(TopDestSSR)+(0,0.2)$);
				\draw[arrow noise] (BallTop) to [out=100, in=0]
				node[midway, above=0pt, xshift=20pt, yshift=5pt, highlight noise] {Noise ($1{-}\lambda$)}
				($(StepHigh)+(0.2,0)$);
			\end{tikzpicture}
			\par\vspace{0.3em}{\small\textbf{(a)} Competition of dynamics.}
		\end{minipage}\hfill
		\begin{minipage}[b]{0.48\textwidth}
			\centering
			\begin{tikzpicture}[>=Latex]
				\def\uh{0.6}
				\def\xpos{0}
				\foreach [count=\xi] \w/\h/\lbl in {
					0.7/7/N, 0.25/6/{}, 0.35/5.2/{},
					0.5/4.4/k, 0.6/3.4/{\dots}, 0.3/2.6/{},
					0.9/1.8/j, 0.25/1.2/{}, 0.6/0.8/1}{
					\draw[stair] (\xpos,0) rectangle ++(\w,\h*\uh);
					\ifx\lbl\empty\else \node[state label] at (\xpos+0.5*\w, 0.5*\h*\uh) {$\lbl$}; \fi
					\ifnum\xi=4 \coordinate (TopDestNoise) at (\xpos+0.5*\w, \h*\uh); \fi
					\ifnum\xi=7 \coordinate (TopOrigin) at (\xpos+0.5*\w, \h*\uh); \fi
					\pgfmathsetmacro{\newx}{\xpos+\w}
					\xdef\xpos{\newx}
				}
				\coordinate (BallPos) at ($(TopOrigin)+(0, 0.18)$);
				\coordinate (BallTop) at ($(TopOrigin)+(0, 0.36)$);
				\shade[ball] (BallPos) circle (0.18);
				\draw[arrow noise] (BallTop) to [out=110, in=0]
				node[midway, above=1pt, xshift=15pt, yshift=5pt, highlight noise] {Jump ($1{-}\lambda$)}
				($(TopDestNoise)+(0.2,0)$);
			\end{tikzpicture}
			\par\vspace{0.3em}{\small\textbf{(b)} Detail of the noise mechanism.}
		\end{minipage}
		\caption{Noisy SSR in the discrete regime (kernel~\eqref{eq:noisy_kernel_disc}). (a) From state $j$: the blue arrow indicates SSR relaxation toward $k<j$ (probability $\lambda_j$), while the orange arrow shows a possible noise excitation (probability $1{-}\lambda_j$). (b) The noise component allows upward transitions to states $k>j$, inaccessible under pure SSR. The continuous dynamics (Eq.~\eqref{eq:noisy_kernel_cont}) is schematized in Fig.~\ref{fig:ssr_continuo_captura}.}
		\label{fig:ssr_ruido}
	\end{figure}
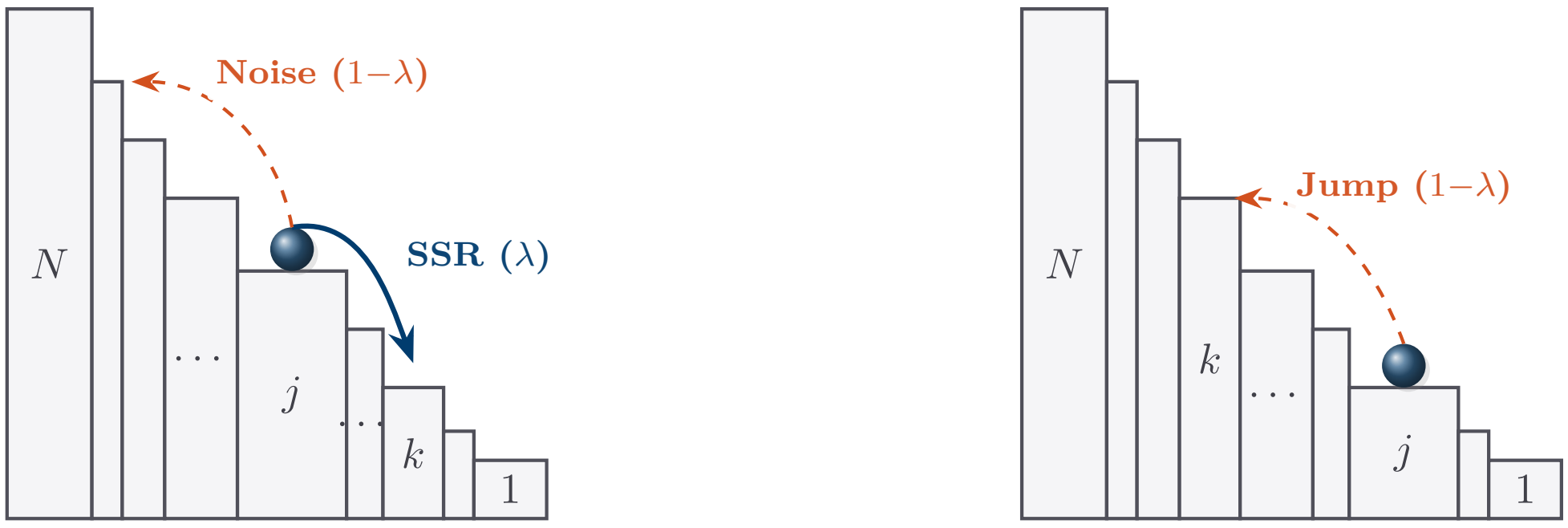

	\noindent
	\emph{Transition kernel: discrete regime.}
	In the discrete case, with $s=j$ (source state) and $s'=k$ (target state), the mixed kernel is written as
	\begin{equation}
		P(k|j) =
		\begin{cases}
			\lambda_j\,\dfrac{q_k}{g(j{-}1)} + (1-\lambda_j)\,q_k
			& \text{if } k < j, \\[8pt]
			(1-\lambda_j)\,q_k
			& \text{if } k \ge j.
		\end{cases}
		\label{eq:noisy_kernel_disc}
	\end{equation}
	For $k<j$ both dynamics contribute (state $k$ is accessible through both SSR and noise), while for $k\ge j$ only noise permits the transition (SSR forbids the ascent).
	Figure~\ref{fig:ssr_ruido} illustrates this competition. \\
	
	\noindent
	\emph{Transition kernel: continuous regime.}
	In the continuous case, with $s=x$ and $s'=y$, the mixed kernel is the direct integral counterpart:
	\begin{equation}
		P(y|x) =
		\begin{cases}
			\lambda(x)\,\dfrac{q(y)}{g(x)} + (1-\lambda(x))\,q(y)
			& \text{if } y < x, \\[8pt]
			(1-\lambda(x))\,q(y)
			& \text{if } y \ge x.
		\end{cases}
		\label{eq:noisy_kernel_cont}
	\end{equation}
	The interpretation is identical to the discrete case, with the caveat that $P(y|x)$ is a conditional density (it has units of $y^{-1}$) and the normalization $\int_0^N P(y|x)\,dy=1$ is verified directly using $\int_0^x q(y)/g(x)\,dy=1$ and $\int_0^N q(y)\,dy=1$.
	Figure~\ref{fig:ssr_continuo_captura} (presented later, along with the corresponding stationary solution) schematically shows the dynamics in this regime.
	
	The common structural form of Eqs.~\eqref{eq:noisy_kernel_disc} and~\eqref{eq:noisy_kernel_cont} reflects the underlying principle: $\lambda$ weights the SSR component (restricted to the subspace $\Omega(s)$) and $1-\lambda$ weights the noise component (over the full $\Omega_N$), preserving the convex-mixture structure characteristic of the process.
	
	\subsubsection{Discrete stationary solution with noise}
	\label{subsubsec:sol_discreta_ruido}
	
	The stationarity condition $p_k = \sum_{j=1}^{N} P(k|j)\,p_j$ is expanded by substituting the kernel~\eqref{eq:noisy_kernel_disc}.
	By separating the sum into contributions $j\le k$ (where only the noise acts) and $j>k$ (where both mechanisms act), and factoring $q_k$, one obtains
	\begin{equation}
		\frac{p_k}{q_k} = \underbrace{\sum_{j=1}^N (1-\lambda_j)\,p_j}_{\displaystyle C\;\text{(indep.\ of }k\text{)}}
		+ \sum_{j=k+1}^N \lambda_j\,\frac{p_j}{g(j{-}1)}.
		\label{eq:master_discrete}
	\end{equation}
	The first term $C$ depends on the complete distribution $p$ but not explicitly on $k$, and represents the global contribution of the noise, which redistributes probability over the entire space.
	The second term contains the specific contribution of the SSR mechanism from higher states.
	
	To eliminate $C$, Eq.~\eqref{eq:master_discrete} is written for two consecutive states $k$ and $k{+}1$ and they are subtracted: the $C$ terms cancel out and the difference of partial sums produces exactly the term $j=k{+}1$, resulting in the \emph{fundamental recurrence}:
	\begin{equation}
		\frac{p_{k+1}}{q_{k+1}} - \frac{p_k}{q_k}
		= -\lambda_{k+1}\,\frac{p_{k+1}}{g(k)}.
		\label{eq:recurrence}
	\end{equation}
	Regrouping to solve for $p_{k+1}$ as a function of $p_k$ and iterating from $k=1$, the intermediate ratios $q_{k+1}/q_k$ cancel out in cascade, yielding the exact solution in product form:
	\begin{equation}
			p_k = \frac{q_k}{Z_{\lambda,q}}\prod_{i=2}^{k} 
			\left(1+\lambda_i\,\frac{q_i}{g(i{-}1)}\right)^{\!-1}\!,
			\label{eq:pk_exact}
	\end{equation}
	where $Z_{\lambda,q}=q_1/p_1$ is the normalization constant, fixed by $\sum_k p_k=1$.
	The product starts at $i=2$ because the state $k=1$ is absorbing: upon reaching it, the particle is redistributed among higher states according to $q_k$, initiating a new independent cycle.
	Thus, Eq.~\eqref{eq:pk_exact} describes the stationary distribution over the transient zone $\{2,\dots,N\}$; the value at the capture state $k=1$ is fixed by the global normalization condition.
	
	Eq.~\eqref{eq:pk_exact} admits an equivalent exponential representation,
	\begin{equation}
		p_k = \frac{q_k}{Z_{\lambda,q}}\exp\!\left[-\sum_{i=2}^{k}
		\ln\!\left(1+\lambda_i\,\frac{q_i}{g(i{-}1)}\right)\right],
		\label{eq:pk_exp}
	\end{equation}
	which will be convenient for analyzing how the relative magnitude of the term $\lambda_i q_i/g(i{-}1)$ controls the shape of the stationary distribution (weak and non-weak  coupling regimes, Sec.~\ref{subsec:canonico_y_acoplamiento}).
	
	\subsubsection{Continuous stationary solution with noise}
	\label{subsubsec:sol_continua_ruido}
	
	In the continuous regime, the partition of the domain introduced in Sec.~\ref{subsec:espacio} induces a piecewise solution that reflects the distinction between the transient zone and the capture zone.
	This piecewise structure is specific to the continuum and has no analog in the discrete regime, where ``capture'' is reduced to the single state $k=1$. \\
	
	\noindent
	\emph{Transient zone $(1,N]$.}
	Here $\lambda(x)>0$ and both dynamical components are active.
	Substituting the mixed kernel~\eqref{eq:noisy_kernel_cont} into the integral master equation and factoring $q(x)$:
	\begin{equation}
		\frac{p(x)}{q(x)} = \underbrace{\int_0^N (1{-}\lambda(y))\,p(y)\,dy}_{\displaystyle C\;\text{(indep.\ of }x\text{)}}
		+ \int_x^N \lambda(y)\,\frac{p(y)}{g(y)}\,dy.
		\label{eq:master_cont_expanded}
	\end{equation}
	Differentiating both sides with respect to $x$ yields the separable ODE
	\begin{equation}
		\frac{dp(x)}{dx} = \left[\frac{d\ln q(x)}{dx} - \lambda(x)\,\frac{q(x)}{g(x)}\right]p(x).
		\label{eq:ode}
	\end{equation}
	Integrating from the capture boundary ($x=1$, where the integral vanishes) to a generic state $x>1$ yields
	\begin{equation}
		p_{\lambda,q}(x) = \frac{q(x)}{Z_{\lambda,q}}
		\exp\!\left[-\int_1^x \lambda(y)\,\frac{q(y)}{g(y)}\,dy\right]\!,
		\quad x\in(1,N],
		\label{eq:px_exact}
	\end{equation}
	with $Z_{\lambda,q}=q(1)/p(1)$. \\
	
	\noindent
	\emph{Capture zone $(0,1]$.}
	Here $\lambda(x)=0$ by construction.
	Eq.~\eqref{eq:master_cont_expanded} shows that $p(x)/q(x)$ is constant in this interval (it only depends on $C$).
	Evaluating at $x=1$:
	\begin{equation}
		p(x) = \frac{q(x)}{Z_{\lambda,q}}, \qquad x\in(0,1].
		\label{eq:px_capture}
	\end{equation}
	
	\noindent
	At $x=1$, the transient branch~\eqref{eq:px_exact} gives $p(1)=q(1)/Z_{\lambda,q}$ because the integral vanishes. This value coincides with the capture branch~\eqref{eq:px_capture}.
	The constant $Z_{\lambda,q}$ is fixed by the global normalization $\int_0^N p(x)\,dx=1$.
	
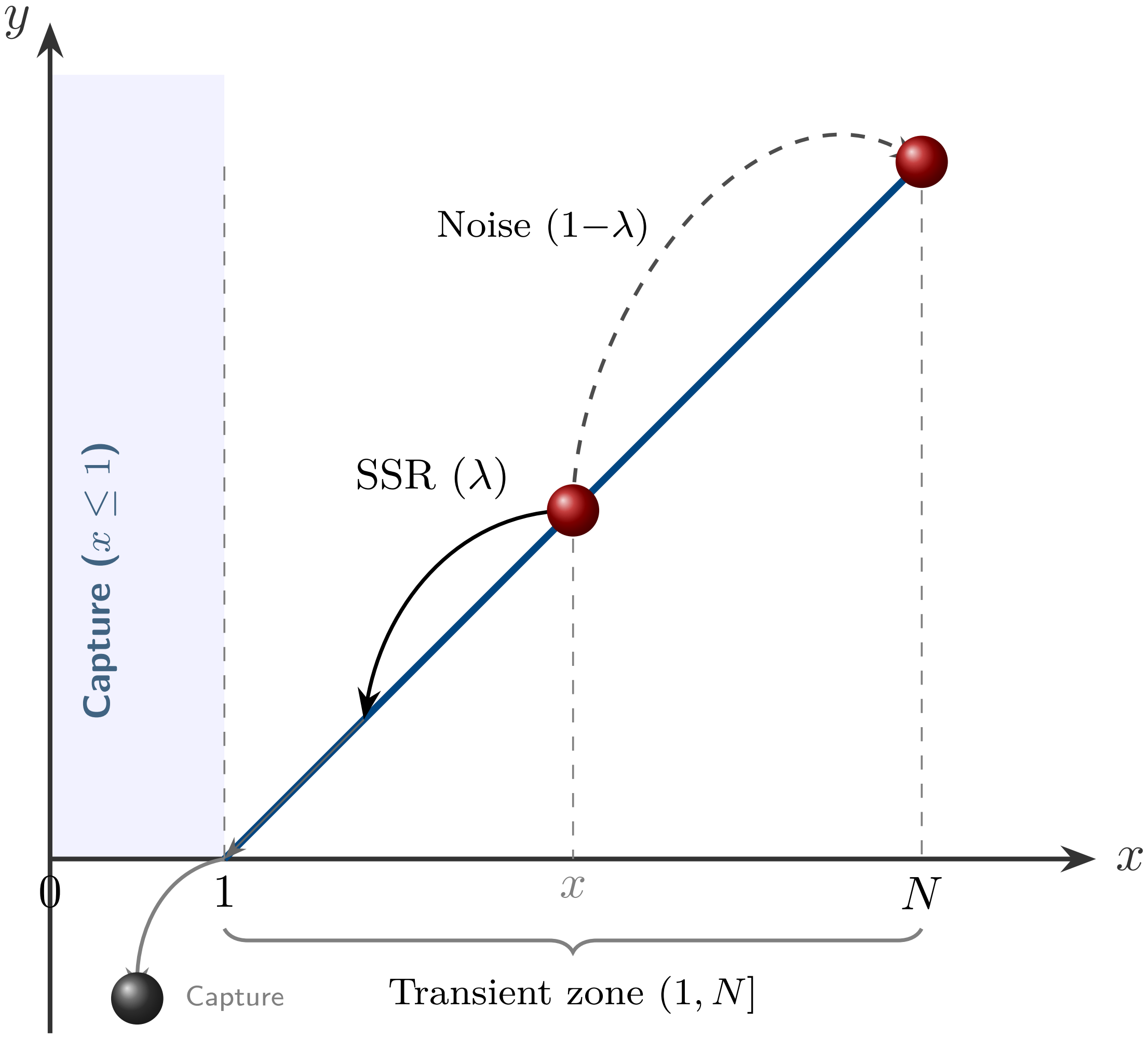
\begin{figure}[!t]
		\centering
		\definecolor{mainblue}{RGB}{0, 70, 130}
		\definecolor{warmgray}{RGB}{80, 80, 90}
		\resizebox{0.95\columnwidth}{!}{%
			\begin{tikzpicture}[scale=1.3, >=Stealth]
				\tikzset{
					axis/.style={->, line width=1pt, color=black!80},
					important line/.style={line width=1.5pt, mainblue},
					guide line/.style={dashed, thin, gray},
					highlight/.style={fill=white, fill opacity=0.9,
						text opacity=1, inner sep=2pt,
						font=\footnotesize, text=black},
					ball/.style={ball color=red!70!black, circle,
						radius=0.15},
					sink/.style={ball color=gray!50!black, circle,
						radius=0.12}
				}
				\coordinate (O) at (0,0);
				\coordinate (X_axis_end) at (6,0);
				\coordinate (Y_axis_end) at (0,4.8);
				\coordinate (Base) at (1,0);
				\coordinate (N_point) at (5,4);
				\coordinate (N_proj) at (5,0);
				\coordinate (x_pos) at (3,2);
				\coordinate (x_proj) at (3,0);
				\coordinate (next_step) at (1.8, 0.8);
				\coordinate (Capture) at (0.5,-0.8);
				\begin{scope}[on background layer]
					\fill[blue!5] (0,0) rectangle (1, 4.5);
				\end{scope}
				\node[font=\scriptsize\bfseries\sffamily,
				color=mainblue!50!gray, anchor=south, rotate=90]
				at (0.5, 1.6) {Capture ($x\le 1$)};
				\draw[axis] (0,-1) -- (Y_axis_end) node[left] {$y$};
				\draw[axis] (O) -- (X_axis_end) node[right] {$x$};
				\draw[important line] (Base) -- (N_point);
				\draw[guide line] (Base) -- (1,4);
				\draw[guide line] (N_point) -- (N_proj);
				\draw[guide line] (x_pos) -- (x_proj)
				node[below, font=\small] {$x$};
				\node[below, font=\small] at (0,0) {$0$};
				\node[below, font=\small] at (1,0) {$1$};
				\node[below, font=\small] at (N_proj) {$N$};
				\draw[->, dashed, thick, color=black!70]
				(x_pos) to [out=90, in=150]
				node[midway, above=2pt, xshift=-30pt,
				yshift=-10pt, font=\scriptsize, color=black]
				{Noise ($1{-}\lambda$)}
				(N_point);
				\draw[->, thick, color=black]
				(x_pos) to [out=180, in=80]
				node[midway, xshift=0pt, yshift=20pt, highlight]
				{SSR ($\lambda$)}
				(next_step);
				\draw[->, thin, color=black!60]
				(next_step) to [out=225, in=45] (Base);
				\draw[->, thick, color=gray]
				(Base) to [out=190, in=90] (Capture);
				\shade[ball] (N_point) circle (0.15);
				\shade[ball] (x_pos) circle (0.15);
				\shade[sink] (Capture) circle (0.15)
				node[right=5pt, font=\tiny\sf, color=gray] {Capture};
				\draw[decoration={brace, mirror, amplitude=5pt},
				decorate, thick, gray]
				(1, -0.4) -- (5, -0.4)
				node[midway, below=6pt, font=\scriptsize, color=black]
				{Transient zone $(1,N]$};
			\end{tikzpicture}
		}
		\caption{Continuous SSR with noise. The particle at $x\in(1,N]$ can relax (SSR, probability $\lambda$) or jump randomly (noise, probability $1{-}\lambda$). The region $(0,1]$ is the capture zone where $\lambda=0$ and the cycle restarts. The stationary solution is piecewise (Eqs.~\eqref{eq:px_exact}--\eqref{eq:px_capture}).}
		\label{fig:ssr_continuo_captura}
	\end{figure}

	Figure~\ref{fig:ssr_continuo_captura} schematizes the complete process: the SSR component induces relaxation toward lower states, the noise allows random jumps (even upward), and the capture zone acts as a sink where the cycle restarts.
	
	\subsubsection{Structural parallelism between the regimes}
	\label{subsubsec:paralelismo}
	
	Solutions~\eqref{eq:pk_exact} and~\eqref{eq:px_exact} share a common structure that is convenient to make explicit.
	Both have the form
	\begin{equation}
		p = \frac{q}{Z}\times\underbrace{\text{attenuation factor}}_{\text{encodes the SSR dynamics}},
		\label{eq:estructura_comun}
	\end{equation}
	where the attenuation factor is a product (discrete case) or an exponential of an integral (continuous case) of the same integrand $\lambda(y)\,q(y)/g(y)$.
	This common integrand suggests introducing a dimensionless parameter that measures, in each state, the local intensity of the coupling between the SSR relaxation and the structure of the prior.
	
	\begin{definition}[Coupling parameter]
		\label{def:acoplamiento}
		The dimensionless parameter
		\begin{equation}
			\begin{aligned}
				\kappa_k &:= \lambda_k\,\frac{q_k}{g(k{-}1)} && \text{(discrete)},\\[4pt]
				\kappa(x) &:= \lambda(x)\,\frac{q(x)}{g(x)} && \text{(continuous)},
			\end{aligned}
			\label{eq:acoplamiento}
		\end{equation}
		measures the local intensity of the coupling between the SSR relaxation and the CDF of the prior.
	\end{definition}
	
	With this parameter, Table~\ref{tab:paralelo} summarizes the structural correspondence between both regimes.
	
	\begin{table}[!t]
		\centering
		\caption{Correspondence between the discrete and continuous stationary solutions of the SSR process with noise. The dimensionless parameter $\kappa$ measures the local intensity of the SSR--prior coupling.}
		\label{tab:paralelo}
		\footnotesize
		\renewcommand{\arraystretch}{1.3}
		\resizebox{\columnwidth}{!}{%
		\begin{tabular}{@{}lll@{}}
			\toprule
			& Discrete & Continuous \\
			\midrule
			Prefactor & $q_k / Z_{\lambda,q}$ & $q(x) / Z_{\lambda,q}$ \\
			Attenuation & $\displaystyle\prod_{i=2}^{k}\!\left(1{+}\lambda_i\frac{q_i}{g_{i-1}}\right)^{\!-1}$ & $\exp\!\left[-\displaystyle\int_1^x\!\lambda(y)\frac{q(y)}{g(y)}\,dy\right]$ \\ 
			Coupling & $\kappa_k=\lambda_k\,q_k / g(k{-}1)$ & $\kappa(x)=\lambda(x)\,q(x)/g(x)$ \\ 
			Weak approx. & $\exp\!\left(-\sum \kappa_i\right)$ & $\exp\!\left(-\int \kappa(y)\,dy\right)$ \\
			\bottomrule
		\end{tabular}
		}
	\end{table}
	
	This parallelism is not accidental: in the limit $N\to\infty$ with $q_k/g(k{-}1)\to q(x)/g(x)\,dx$, the discrete sum becomes the continuous integral, and the product solution~\eqref{eq:pk_exact} formally converges to the exponential solution~\eqref{eq:px_exact} through the identity $\ln(1+\epsilon)\approx\epsilon$.
	
	\subsection{Canonical system and coupling regimes}
	\label{subsec:canonico_y_acoplamiento}
	
	Up to this point, the prior $q(x)$ has been treated as a generic function.
	A case of particular importance, and one of  the important objects of this manuscript, is that in which $q(x)$ does not introduce any structural bias between states: the uniform prior $q_0=1/N$.
	Next, the corresponding \emph{canonical system} is defined, and the coupling parameter that controls the statistical regimes of the problem is formally introduced.
	
	\subsubsection{The canonical system}
	
	The \emph{canonical system} is defined as the pair $\{q_0,\lambda_0(x)\}$ corresponding to a uniform prior.
	Its specific form depends on the regime:
	\begin{equation}
		q_0(x) = \frac{1}{N},\;\; g_0(x) = \frac{x}{N},\;\; x\in(0,N]
		\qquad\text{(continuous)},
		\label{eq:canonico_def_cont}
	\end{equation}
	\begin{equation}
		q^0_k = \frac{1}{N},\;\; g^0(k) = \frac{k}{N},\;\; k\in\{1,\dots,N\}
		\qquad\text{(discrete)}.
		\label{eq:canonico_def_disc}
	\end{equation}
	In both cases the prior does not distinguish states: the entirety of the statistical structure of the system is encoded in the driving function $\lambda_0$, which thus becomes the \emph{sole} functional parameter of the model. \\
	
	\noindent
	\emph{Continuous regime.}
	Under a uniform prior, the quotient $q_0/g_0(x) = 1/x$ and the derivative $d\ln q_0/dx = 0$, so that the ODE~\eqref{eq:ode} is radically simplified to
	\begin{equation}
		\frac{d\ln p(x)}{dx} = -\frac{\lambda_0(x)}{x}.
		\label{eq:ode_canonico}
	\end{equation}
	Integrating from the capture boundary ($x=1$) to a generic state $x>1$, and completing with the constant solution in the capture zone, the piecewise canonical stationary distribution is obtained:
	\begin{equation}
		\begin{split}
		p_{\lambda_0,q_0}(x)
		&=p_{\lambda_0,q_0}(1)\\[-2pt]
		&\quad{}\times
		\begin{cases}
			1, & x\in(0,1], \\[6pt]
			\displaystyle\exp\!\left(-\int_1^x \frac{\lambda_0(y)}{y}\,dy\right), & x\in(1,N].
		\end{cases}
		\end{split}
		\label{eq:sol_canonico}
	\end{equation}
	Conversely, given a target distribution $p(x)$, the canonical driving function 
	$\lambda_0(x)$ necessary to generate it is obtained directly by solving Eq.~\eqref{eq:ode_canonico}:
	\begin{equation}
		\lambda_0(x) = -x\,\frac{d}{dx}\ln p(x),
		\qquad x\in(1,N].
		\label{eq:lambda0_uniform}
	\end{equation} \\
	
	\noindent
	\emph{Discrete regime.}
	Analogously, under $q_0^k = 1/N$ the quotient $q_0^k/g_0(k{-}1) = 1/(k-1)$, and the fundamental recurrence~\eqref{eq:recurrence} reduces to
	\begin{equation}
		\frac{p_{k+1}}{p_k} = \left(1+\frac{\lambda_0^{k+1}}{k}\right)^{\!-1}.
		\label{eq:recurrence_canonico_disc}
	\end{equation}
	Iterating from $k=1$, the discrete canonical stationary distribution is obtained
	\begin{equation}
		p_{\lambda_0,q_0}(k) = p(1)\exp\!\left[-\sum_{j=2}^{k}
		\ln\!\left(1 + \frac{\lambda_0^j}{j-1}\right)\right],
		\label{eq:sol_canonico_disc}
	\end{equation}
	which is the direct structural analog of Eq.~\eqref{eq:sol_canonico}: the integrand $\lambda_0(y)/y$ is replaced by its finite difference $\ln(1+\lambda_0^j/(j-1))$, and the integral by a sum.
	The inverse relation is obtained by solving for $\lambda_0^k$ from Eq.~\eqref{eq:recurrence_canonico_disc}:
	\begin{equation}
		\lambda_0^k = (k-1)\!\left(\frac{p_{k-1}}{p_k}-1\right),
		\label{eq:lambda0_uniform_disc}
	\end{equation}
	which is the discrete analog of Eq.~\eqref{eq:lambda0_uniform}.
	The closed form of this expression for specific target distributions—and its relation to the general formula for an arbitrary prior—is developed in Sec.~\ref{subsec:discrete_inverse}.
	
	\noindent
	Eqs.~\eqref{eq:lambda0_uniform} and~\eqref{eq:lambda0_uniform_disc} exhibit the special role of the uniform prior: when the prior structure is trivial, the driving function is determined directly by the logarithmic derivative (or difference) of the target distribution, without the intervention of geometric factors.
	The canonical system thus plays the role of a \emph{reference space}: in Sec.~\ref{sec:equivalence} it will be demonstrated that \emph{any} SSR system with an arbitrary prior admits an exact representation in this space, with an appropriately transformed driving function $\lambda_0$.
	For convenience, throughout the rest of the article the dimensionless variable $u=x/N\in(0,1]$ (analogously, $u_k=k/N$ in the discrete case) is introduced when it is convenient to express parametric restrictions independently of the system size.
	
	\subsubsection{Weak and non-weak coupling regimes}
	\label{subsubsec:acoplamiento_def}
	
	The parameter $\kappa$ introduced in Def.~\ref{def:acoplamiento} controls the qualitative structure of the stationary distribution.
	The distinction gains its most transparent expression in the discrete regime, where the exact solution~\eqref{eq:pk_exact} has a product form and the non-linear character of $\ln(1+\kappa)$ generates two algebraically distinct regimes.
	
	\begin{definition}[Discrete coupling regimes]
		\label{def:regimenes}
		In the discrete regime, two regimes are distinguished according to the magnitude of $\kappa_k$:
		\begin{itemize}
			\item \textbf{Weak coupling regime:} $\kappa_k\ll 1$. The approximation $\ln(1+\kappa)\approx\kappa$ is valid and the product solution~\eqref{eq:pk_exact} leads to the exponential form
			\begin{equation}
				p_k \approx \frac{q_k}{Z_{\lambda,q}}\exp\!\left(-\sum_{i=2}^{k}\kappa_i\right),
				\label{eq:pk_weak}
			\end{equation}
			generating light-tailed distributions (exponential, Gamma, Weibull, etc.).
			\item \textbf{Non-weak coupling regime:} 
			The linearization $\ln(1+\kappa)\approx\kappa$ 
			 breaks down and the non-linear multiplicative structure of~\eqref{eq:pk_exact} becomes essential, giving rise to heavy-tailed distributions ($q$-exponentials, power laws with cutoff).
		\end{itemize}
	\end{definition}
	
\noindent
	In the continuous regime, the exact solution~\eqref{eq:px_exact} already has an exponential form—with $\kappa(y)$ acting as an integrated coupling density—so there is no ``weak approximation'' in the same algebraic sense: the closed formula does not require linearizing any logarithm.
	The generation of light or heavy tails is accomplished directly through the functional form of $\kappa(y)$ and the asymptotic behavior of $\int_1^x\kappa(y)\,dy$: if it grows more slowly than $\ln x$, heavy tails are obtained; if it grows more rapidly, light tails are obtained.
	Therefore, although the parameter $\kappa$ controls the qualitative structure in both regimes, the weak $\leftrightarrow$ non-weak  transition as an \emph{algebraic mechanism} is specific to the discrete regime.
	
	This distinction will be central in 
	Sec.~\ref{subsec:tsallis}, where it will be show that $q$-exponential distributions emerge precisely when the discrete system operates in the non-weak coupling regime.

	\subsubsection{Numerical validation of the canonical model}
	\label{subsubsec:validacion_base}
	
	The derived analytical solutions are validated by means of Monte Carlo simulation for the canonical system with a uniform prior measure.
	The algorithm reproduces the dynamics of the discrete SSR process with noise: at each restart, the process is initialized in the maximum state $k=N$ and evolves stochastically according to $\lambda_0^{\mathrm{dist}}(k)$ until reaching the capture region.
	A constant sampling depth of $R=10^7$ events is maintained across all configurations.
	
\begin{figure}[!t]
		\centering
		\safeincludegraphics[width=0.95\textwidth, height=0.32\textheight, keepaspectratio]{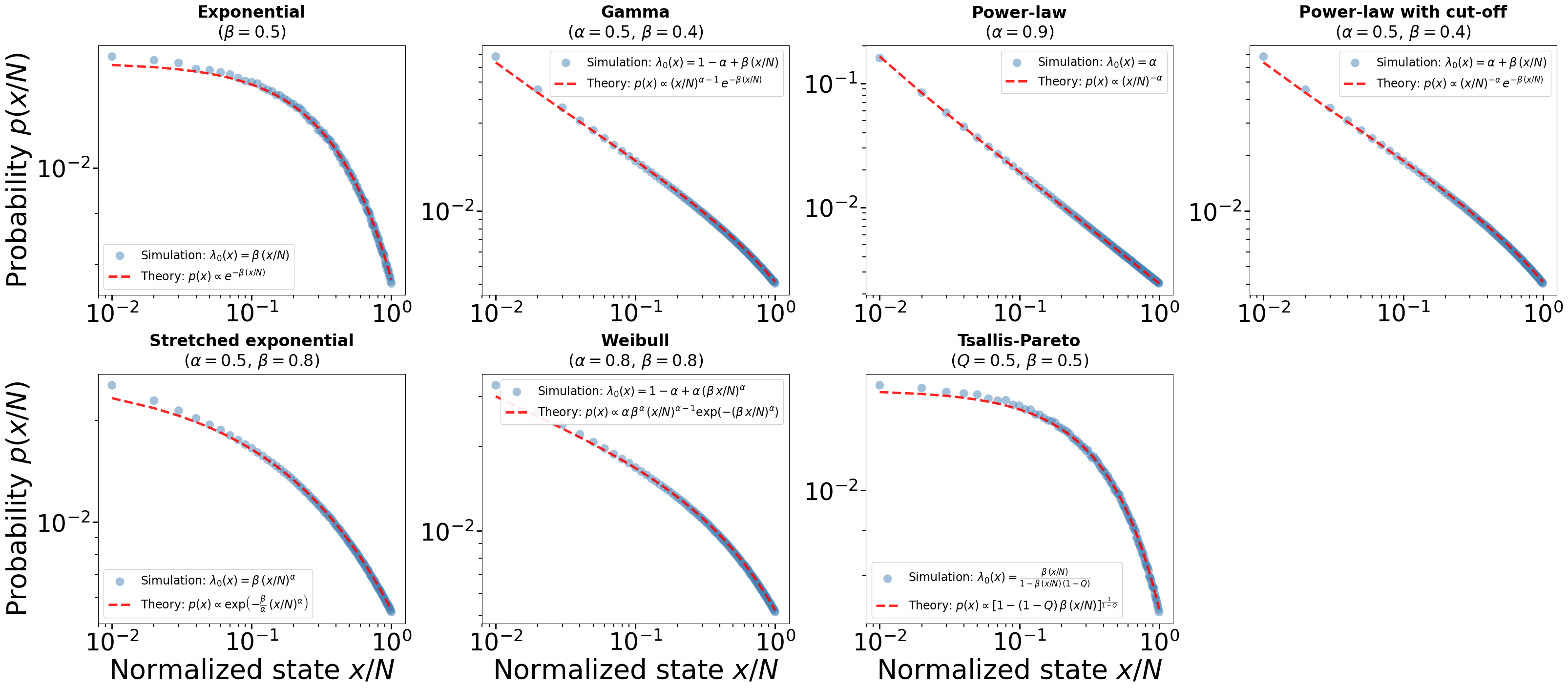}
		\caption{Comparison between Monte Carlo simulation (blue dots, $R=10^7$ events) and theoretical prediction (dashed red line) for $N=100$ states under a uniform prior, with $u=x/N$. Parameters: $\alpha=0.9$ (power law), $\beta=0.5$ (exponential), $\alpha=0.5,\,\beta=0.4$ (power law with cutoff and gamma), $\alpha=0.5,\,\beta=0.8$ (stretched exponential), $\alpha=0.8,\,\beta=0.8$ (Weibull), $Q=0.5,\,\beta=0.5$ (Tsallis--Pareto).}
		\label{fig:sim_N100}
	\end{figure}

\begin{figure}[!t]
		\centering
		\safeincludegraphics[width=0.95\textwidth, height=0.32\textheight, keepaspectratio]{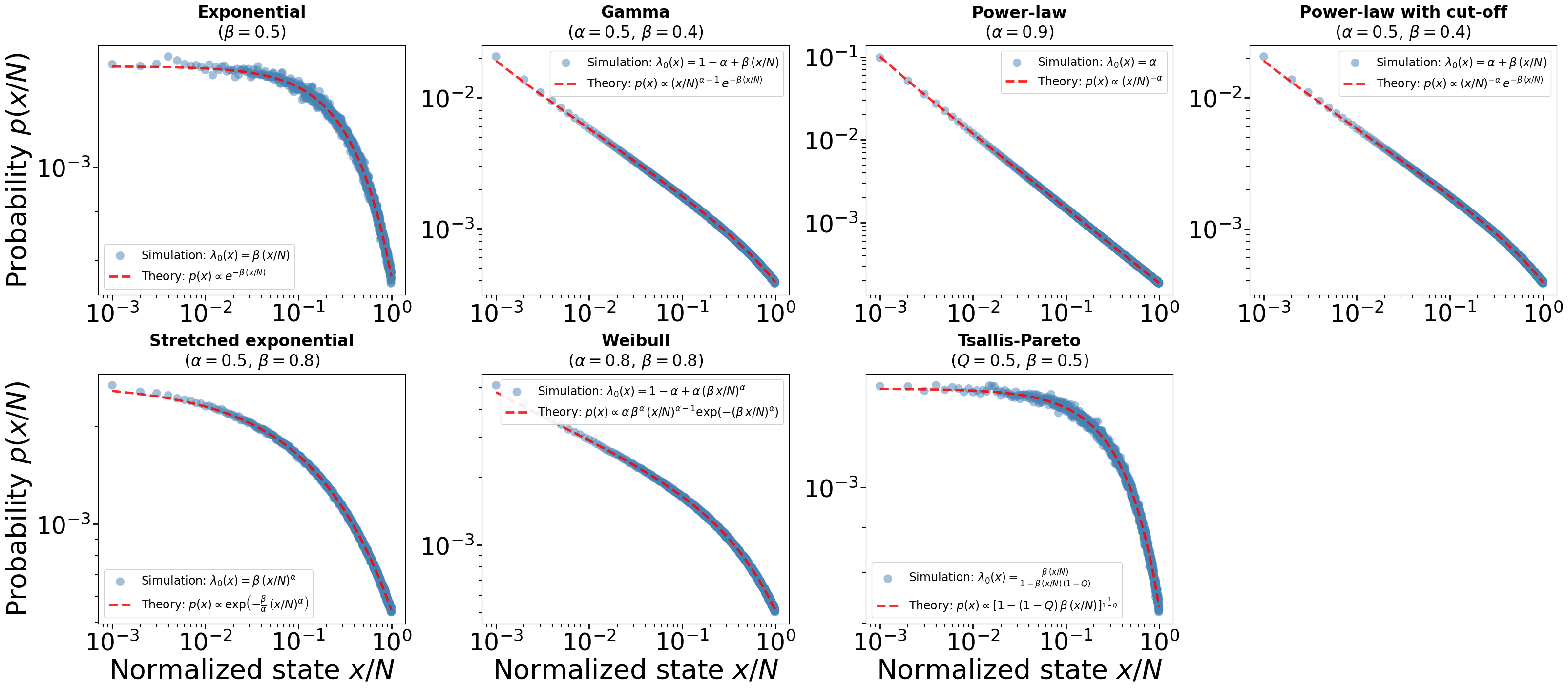}
		\caption{Results for $N=1\,000$ states ($R=10^7$ events). Same parameters as Fig.~\ref{fig:sim_N100}. Global agreement is observed with slight dispersion in the low-probability tails, consistent with $\epsilon\approx\sqrt{N/R}\approx 1\%$.}
		\label{fig:sim_N1000}
	\end{figure}

	Figs.~\ref{fig:sim_N100}--\ref{fig:sim_N1000} show the comparison for $N\in\{100,1000\}$.
	For $N=100$, the high sampling density produces a practically exact agreement with negligible statistical dispersion.
	As the system size increases, the central tendency remains correctly captured while the dispersion in the low-probability tails grows as $\epsilon\approx\sqrt{N/R}$, consistent with Poisson counting statistics.
	Formally, modeling the number of visits $C_k$ to the state $k$ as a random variable with $E[C_k]=R\cdot p(k)$ and Poisson variance, the relative error is $\epsilon_k=1/\sqrt{R\cdot p(k)}$.
	For a uniform distribution ($p(k)\approx 1/N$), this yields $\epsilon(N)\approx\sqrt{N/R}$: for $N=100$, $\epsilon\approx 0.3\%$; for $N=10^3$, $\epsilon\approx 1\%$.
	
	\section{The inverse problem in SSR with noise}
	\label{sec:inverse}
	
	The inverse problem consists of determining the driving function $\lambda(x)$ necessary to generate a target distribution $p(x)$, given a prior $q(x)$.
	This formulation is central to any empirical application of the formalism, as it allows translating an observed statistical law to an underlying dynamical hypothesis.
	Next, the solution of the inverse problem in both regimes is presented—starting with the continuous case already established in Ref.~\cite{corominas4} and then solving the discrete case, which constitutes an original contribution of this work—and a particular dynamical regime that gives rise to $q$-exponential distributions is analyzed.
	
	\subsection{Continuous inverse problem}
	\label{subsec:inv_continuo}
	
	The ODE~\eqref{eq:ode} is solved directly for $\lambda(x)$, producing the general expression
	\begin{equation}
		\lambda(x) = \frac{g(x)}{q(x)}\,\frac{d}{dx}\ln\!\left(\frac{q(x)}{p(x)}\right), \quad x\in(1,N].
		\label{eq:lambda_inverse_cont}
	\end{equation}
	For the uniform prior $q_0=1/N$, Eq.~\eqref{eq:lambda0_uniform} is recovered: $\lambda_0^{\mathrm{dist}}(x)=-x\,d\ln p/dx$.
	Table~\ref{tab:continuous} summarizes the results for seven distribution families, along with the parametric conditions that guarantee $\lambda_0\in[0,1]$.
	The detailed case-by-case derivations appear in Appendix~\ref{app:continuous}.
	
	\begin{table}[!t]
		\centering
		\caption{Driving functions $\lambda_0^{\mathrm{dist}}(x)$ and stationary distributions $p(x)$ under a uniform prior, with $u=x/N\in(1/N,1]$. The conditions ensure $\lambda_0^{\mathrm{dist}}\in[0,1]$.}
		\label{tab:continuous}
		\scriptsize
		\setlength{\tabcolsep}{3pt}
		\renewcommand{\arraystretch}{0.95}
		\begin{tabular}{@{}llll@{}}
			\toprule
			Distribution & $\lambda_0^{\mathrm{dist}}(x)$ & $p(x)$ & Conditions \\
			\midrule
			Power law & $\alpha$ & $u^{-\alpha}$ & $0\leq\alpha\leq 1$ \\
			Exponential & $\beta u$ & $e^{-\beta u}$ & $0<\beta\leq 1$ \\
			Power law+cutoff & $\alpha+\beta u$ & $u^{-\alpha}e^{-\beta u}$ & $0<\alpha<1$, $\beta\leq 1{-}\alpha$ \\
			Gamma & $1{-}\alpha{+}\beta u$ & $u^{\alpha-1}e^{-\beta u}$ & \makecell[l]{$\alpha>0$, $\beta>0$; if $\alpha\leq1$: $\beta\leq\alpha$;\\ if $\alpha>1$: $\alpha-1<\beta\leq\alpha$ and $N<\alpha/(\alpha-1)$} \\
			Stretched exp. & $\beta u^\alpha$ & $e^{-(\beta/\alpha)u^\alpha}$ & $\alpha>0$, $0<\beta\leq 1$ \\
			Weibull & $1{-}\alpha{+}\alpha(\beta u)^\alpha$ & $\alpha\beta^\alpha u^{\alpha-1}e^{-(\beta u)^\alpha}$ & \makecell[l]{$\alpha>0$, $\beta>0$; if $\alpha>1$: $\beta\geq(1-1/\alpha)^{1/\alpha}$;\\ $\beta\leq 1$ for $\alpha\leq1$} \\
			Tsallis--Pareto & $\tfrac{\beta u}{1-\beta u(1-Q)}$ & $[1{-}(1{-}Q)\beta u]^{\frac{1}{1-Q}}$ & \makecell[l]{$\beta>0$, $Q\in\mathbb{R}$; if $Q<2$: $\beta\leq 1/(2-Q)$;\\ if $Q\geq2$: no upper bound} \\
			\bottomrule
		\end{tabular}
	\end{table}

	\subsection{Discrete inverse problem}
	\label{subsec:discrete_inverse}
	
	The inverse problem in the discrete regime has not been previously formalized in the SSR literature; its resolution constitutes an original contribution of this work.
	Starting with the knowledge of $p_k$ and $q_k$, using the 
	fundamental recurrence~\eqref{eq:recurrence} and rearranging to solve for $\lambda_k$, we obtain the general expression, valid for any prior measure $q_k$:
	\begin{equation}
		\lambda_k = \frac{g(k{-}1)}{q_k}\!\left(e^{\Delta\ln q_{k-1}-\Delta\ln p_{k-1}}-1\right),
		\label{eq:lambda_discrete_general}
	\end{equation}
	where $\Delta\ln f_{k-1}=\ln f_k-\ln f_{k-1}$ is the finite logarithmic difference, which plays the role of the logarithmic derivative in the discrete domain.
	For a uniform prior ($\Delta\ln q=0$, $g(k{-}1)/q_k=k{-}1$), it simplifies to:
	\begin{equation}
		\lambda_0^k = (k-1)\!\left(\frac{p_{k-1}}{p_k}-1\right).
		\label{eq:lambda0_discrete}
	\end{equation}
	Table~\ref{tab:discrete} compiles the results for three representative discrete distributions; complete derivations and consistency checks are included in Appendix~\ref{app:discrete}.
	
	\begin{table}[!t]
		\centering
		\caption{Discrete driving functions $\lambda_0^k$ under a uniform prior. $H_{N,\gamma}=\sum_{k=1}^N k^{-\gamma}$ is the generalized harmonic number.}
		\label{tab:discrete}
		\scriptsize
		\setlength{\tabcolsep}{3pt}
		\renewcommand{\arraystretch}{1.0}
		\resizebox{\columnwidth}{!}{%
		\begin{tabular}{@{}llll@{}}
			\toprule
			Dist. & $\lambda_{0}^{k}$ & $p(k)$ & Conditions \\
			\midrule
			Scaled Bernoulli
			& $(k{-}1)\tfrac{1-2\omega}{\omega}$
			& $\omega^{\phi(k)}(1{-}\omega)^{1-\phi(k)}$
			& $N{=}2$; $\omega\in[\tfrac{1}{3},\tfrac{1}{2}]$ \\[2pt]
			Geometric
			& $\tfrac{(k{-}1)\,\theta}{N - \theta}$
			& $(1{-}\tfrac{\theta}{N})^{k-1}\tfrac{\theta}{N}$
			& $0<\theta\leq 1$ \\[2pt]
			Zipf
			& $(k{-}1)\!\left[\!\left(1{+}\tfrac{1}{k{-}1}\right)^{\!\gamma}\!{-}1\right]$
			& $k^{-\gamma}/H_{N,\gamma}$
			& $\gamma\in(0,1]$ \\
			\bottomrule
		\end{tabular}%
		}
	\end{table}
	
\begin{figure}[!t]
		\centering
		\safeincludegraphics[width=0.95\columnwidth, keepaspectratio]{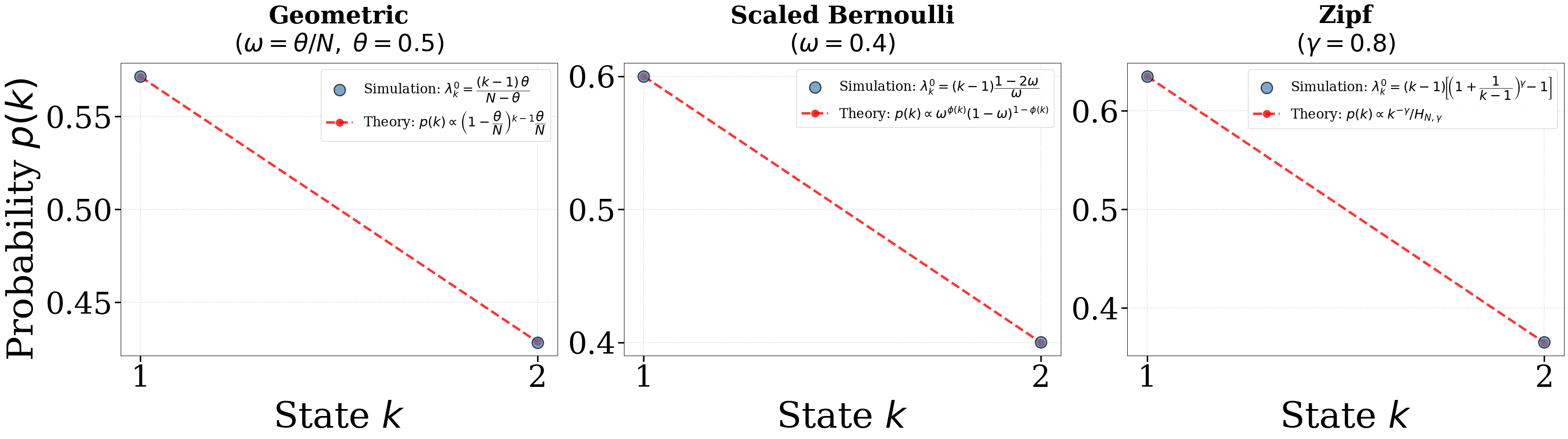}
		\par\vspace{0.15cm}{\small\textbf{(a)} Binary regime ($N=2$): Scaled Bernoulli ($\omega=0.4$), geometric ($\theta=0.5$), 
		and Zipf ($\gamma=0.8$).}
		\vspace{0.3cm}
		
		\safeincludegraphics[width=0.95\columnwidth, keepaspectratio]{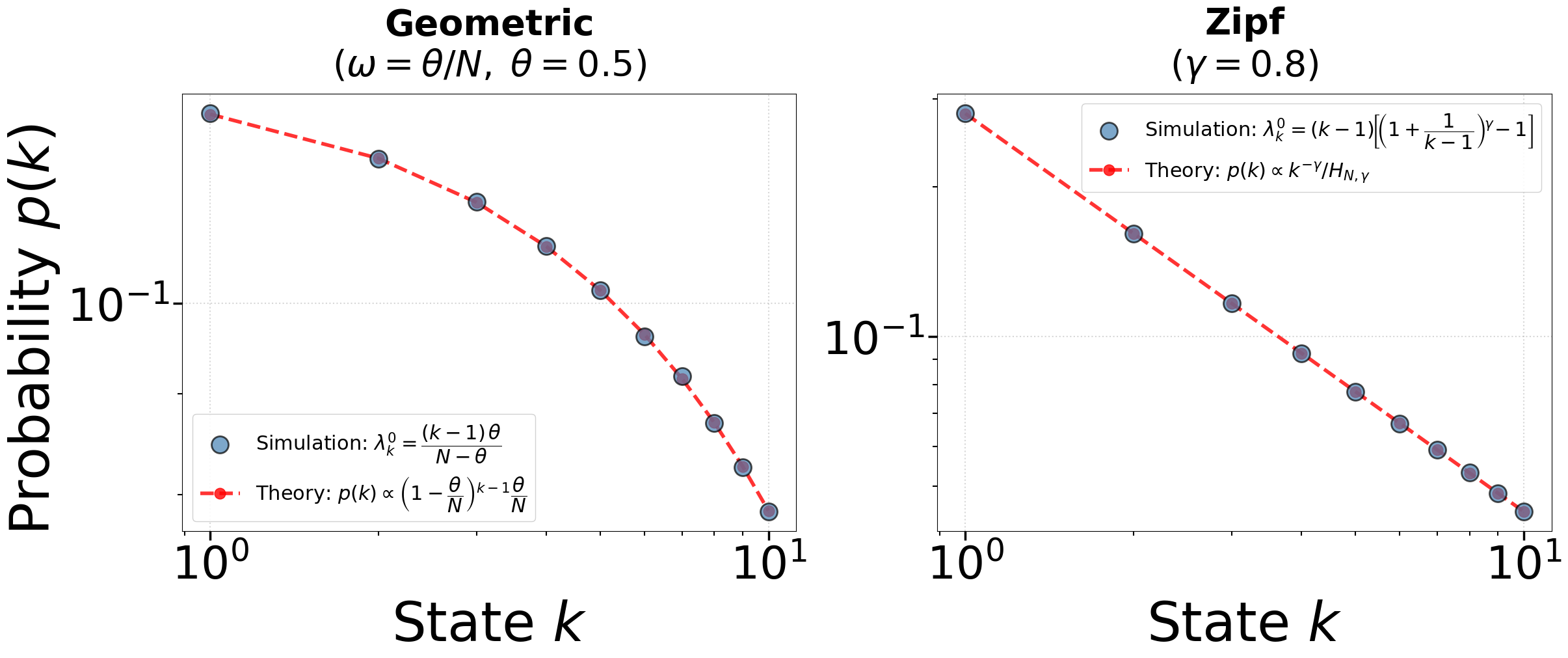}
		\par\vspace{0.15cm}{\small\textbf{(b)} Transition regime ($N=10$): Geometric ($\theta=0.5$) and Zipf ($\gamma=0.8$).}
		\vspace{0.3cm}
		
		\safeincludegraphics[width=0.95\columnwidth, keepaspectratio]{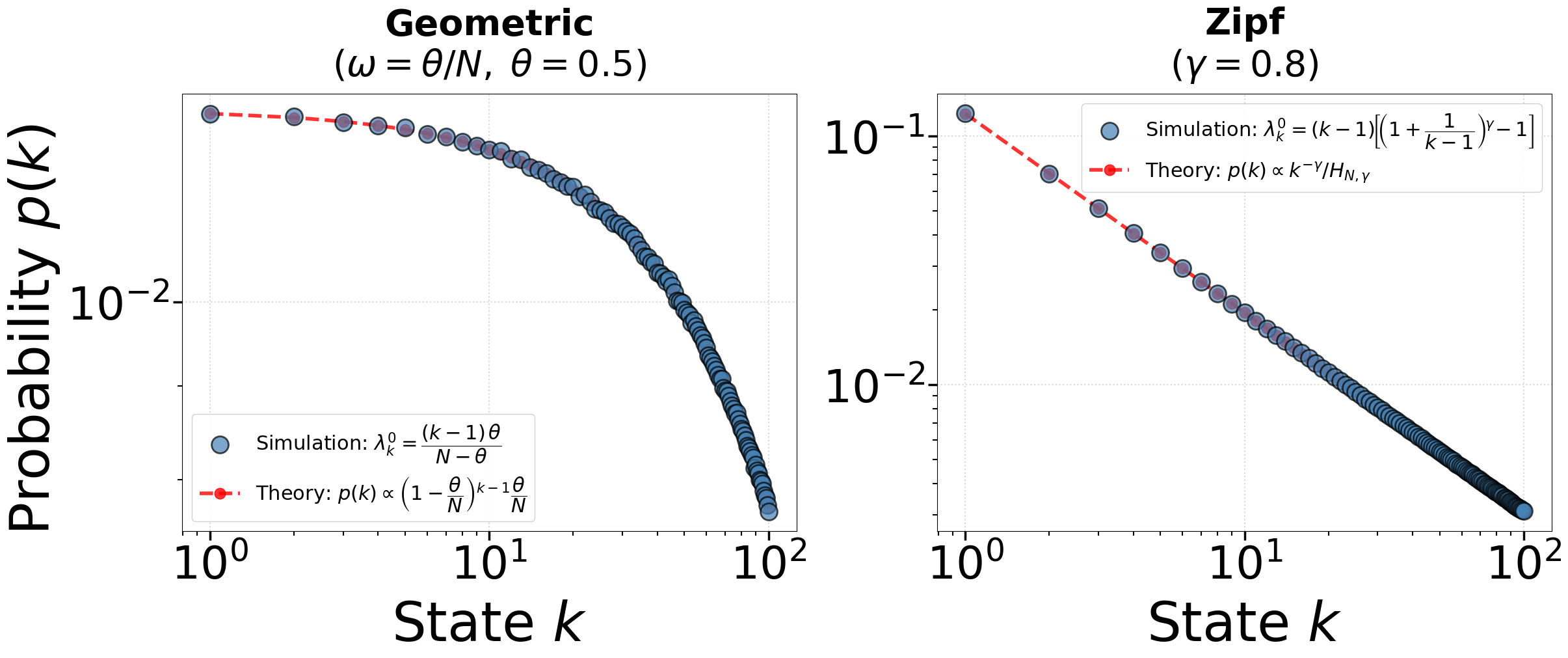}
		\par\vspace{0.15cm}{\small\textbf{(c)} Large-scale regime ($N=100$): Geometric ($\theta=0.5$, $\omega=0.005$) and Zipf ($\gamma=0.8$).}
		\caption{Numerical validation of the discrete inverse problem. Monte Carlo simulation ($R=10^7$ restarts, blue circles) vs. analytical prediction (dashed red line).}
		\label{fig:discrete_validation}
	\end{figure}

	Monte Carlo simulations with $R=10^7$ restarts validate these discrete results for $N\in\{2,10,100\}$ (Fig.~\ref{fig:discrete_validation}).
	For the binary regime ($N=2$), the three distributions recover the theoretical probabilities exactly.
	For $N=10$ and $N=100$, the geometric distribution correctly captures the exponential decay, and the Zipf distribution reproduces the expected heavy-tailed behavior.
	
	\section{Emergence of $\mathfrak{q}$-exponentials in non-weak  coupling}
	\label{subsec:tsallis}
	
	The so-called $\mathfrak{q}$-exponential distributions (we are using $\mathfrak{q}$ instead of the largely used $q$ in the literature not to confuse with $q(x)$ or $q_k$)
	\begin{equation}
		\label{eq:qexp}
		p_{\mathfrak{q}}(x) = 
		\frac{1}{Z_{\mathfrak{q}}} 
		[1+ (1-\mathfrak{q}) \,\beta \, x]^{\frac{1}{1-\mathfrak{q}}}
	\end{equation}
	play a prominent role in Tsallis non-extensive statistics~\cite{tsallis}, where they appear as states that maximize a generalized entropy.
	Their heavy-tailed nature, with algebraic rather than exponential decay, aligns them with the behavior one would expect from an SSR process operating in the non-weak  coupling regime 
	defined in Sec.~\ref{subsubsec:acoplamiento_def}.
	As this distribution occurs ubiquitously in 
	nature, in many different areas like  high-energy physics~\cite{bediaga2000}, as well as  in earthquakes~\cite{Rapisarda_etal2003,Ugur_etal2012}, in economics~\cite{CalvelliCurado2023,tsallis_economics}, in social-sciences networks~\cite{thurner_tsallis2005} etc., 
	the SSR  theoretical approach can 
	give some insights, with respect to  possible shrinkings of the phase-space of these very different phenomena. 
	In this subsection, we make this connection explicit.
	Let us consider Eq.~(\ref{eq:pk_exact}) and a case where 
	$\lambda_k\,q_k/g(k-1)$ is not necessarily much smaller than one, than leading to other distributions than 
	the exponential one, which is shown in Table~\ref{tab:paralelo}. Let us examine, for example, a system where 
	\begin{equation}
	\label{ts1}
	\left(1+\lambda_k\,\frac{q_k}{g(k{-}1)}\right)^{-1} =\left( \frac{k+1}{k}\right)^r \,\,.
	\end{equation}
	Then, the product found in Eq.~(\ref{eq:pk_exact}) turns out to: 
\begin{equation}
	\prod_{i=2}^{k} 
			\left(1+\lambda_i\,\frac{q_i}{g(i{-}1)}\right)^{-1} = 
			\prod_{i=2}^k \left(\frac{i+1}{i}   \right)^r = 2^{-r} (1+k)^r \, .
\end{equation}
Eq.~(\ref{eq:pk_exact}) then, can be written  for this case as: 
\begin{equation}
	p(k) = \frac{q_k}{2^r \,Z} (1+k)^r \, ,
\end{equation}
which is an $\mathfrak{q}$-exponential where the Tsallis-parameters $\mathfrak{q}$ and $\beta$ are equal to $\mathfrak{q} = (r-1)/r$ and $\beta = r$. If $r \rightarrow -r$, then 
$p_k \propto (1+k)^{-r}$, with $\mathfrak{q}=(r+1)/r$ and $\beta = -r$. 
	
    In this last case, of a power-law distribution $p(k)\propto(1+k)^{-r}$ with $r>0$, which is a discrete $q$-exponential form, we have from 
	Eq.~\eqref{eq:lambda0_discrete}:
	\begin{equation}
		\lambda_0^k = (k{-}1)\!\left[\left(1+\frac{1}{k}\right)^{\!r} - 1\right].
		\label{eq:lambda_qexp}
	\end{equation}
	For $k\gg 1$, the Taylor expansion $(1+1/k)^r\approx 1+r/k$ yields $\lambda_0^k\to r$: the generator of $\mathfrak{q}$-exponential distributions is asymptotically a \emph{constant} driving rate, contrasting with the functional rates of light-tailed distributions. \\

	\noindent
	For Eq.~\eqref{eq:lambda_qexp} to effectively generate the $\mathfrak{q}$-exponential form, it must be verified that the system 
	does not 
	operate in the weak coupling regime.
	Evaluating $\kappa_k=\lambda_0^k\cdot q_0^k/g_0(k{-}1)=\lambda_0^k/(k-1)$ under a uniform prior:
	\begin{equation}
		\kappa_k = \left(1+\frac{1}{k}\right)^r - 1 \;\xrightarrow{k\gg 1}\; \frac{r}{k}.
	\end{equation}
	Although $\kappa_k\to 0$ in the limit $k\to\infty$, the \emph{cumulative sum} $\sum\kappa_i$ diverges logarithmically, and the linearization $\ln(1+\kappa_i)\approx\kappa_i$ accumulates a growing error that is precisely what generates the algebraic tail structure.
	In this sense, non-weak coupling should be interpreted 
	as the failure of the linear expansion to capture the integrated behavior.
	
\begin{figure}[!t]
		\centering
		\safeincludegraphics[width=0.92\textwidth, height=0.28\textheight, keepaspectratio]{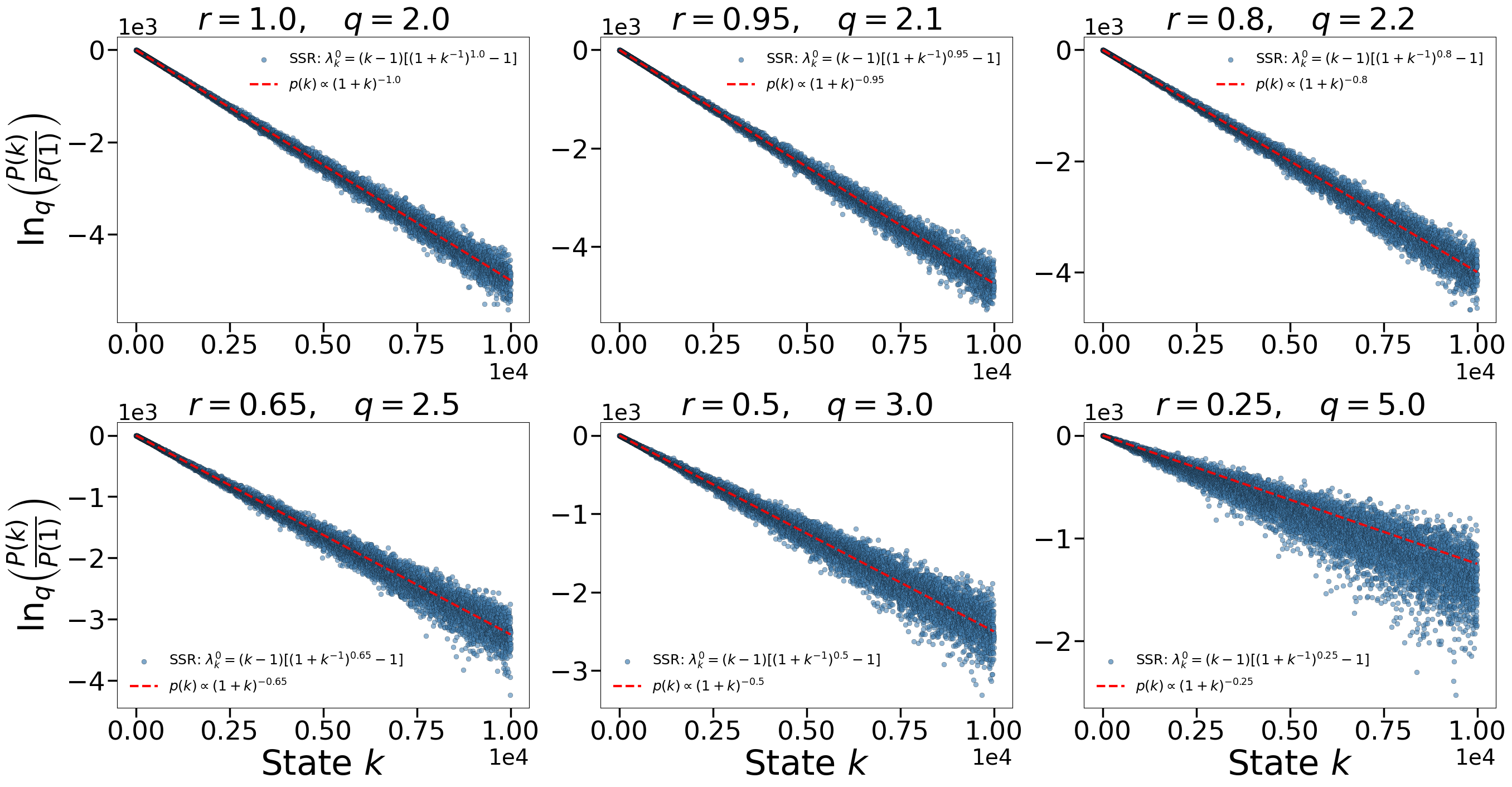}
		\caption{$q$-logarithmic linearization of simulated distributions. The $q$-logarithm function is defined as $\ln_q(x)=(x^{1-q}-1)/(1-q)$ for $x>0, q\ne 1$, and $\ln_1(x)=\ln x$. Each panel applies $\ln_{q}$ with $q=1+1/r$, confirming the exact linear relationship $\ln_q(P(k)/P(1))\propto -k$. Blue circles: Monte Carlo simulation ($R=5\times 10^6$); dashed red line: analytical prediction.}
		\label{fig:qr_forte_lnq}
	\end{figure}

	\noindent
	Monte Carlo simulations with $N=10,000$ states and $5\times 10^6$ restarts, using the exact driving function~\eqref{eq:lambda_qexp}, confirm these predictions for different values of $r\in[0.25, 1.0]$.
	Fig.~\ref{fig:qr_forte_lnq} verifies the $\mathfrak{q}$-exponential identity through linearization: each panel applies the $\mathfrak{q}$-logarithm function $\ln_{\mathfrak{q}}$ with the specific $\mathfrak{q}=1+1/r$ for that distribution, revealing the exact linear relationship $\ln_{\mathfrak{q}}(P(k)/P(1))\propto -k$ predicted analytically (the $\mathfrak{q}$-logarithm function is the inverse 
	function of the $\mathfrak{q}$-exponential function defined in 
	the beginning of Section~\ref{subsec:tsallis}). 
	This linearization simultaneously confirms both the heavy-tailed behavior $P(k)\sim k^{-r}$ and the underlying $\mathfrak{q}$-exponential structure.
	The case $r=1.0$ ($\mathfrak{q}=2.0$) recovers Zipf's law; $r=0.25$ ($\mathfrak{q}=5.0$) corresponds to a superdiffusive regime with very heavy tails.

	The $\mathfrak{q}$-exponential can also be obtained in the case of a non-flat prior $q(x)$. So, if $p(x)$ is a $\mathfrak{q}$-exponential and we know 
	the non-flat prior $q(x)$, the driving function 
	$\lambda_T(x)$ can be obtained by means of eq.~(\ref{eq:lambda_inverse_cont}) where in the place of $p(x)$ we put the $\mathfrak{q}$-exponential distribution. These mechanisms can give  insights to the origin of 
	$\mathfrak{q}$-exponentials in some complex systems. 
	
	\section{Dynamical equivalence and the canonical representation}
	\label{sec:equivalence}
	
	In the previous sections, it has been shown that the stationary distribution depends jointly on the pair $\{q(x),\lambda(x)\}$. 
	It is then natural to ask 
	if a universal representation exist in which all statistical information resides in a single function, over a flat state space?
	The answer, which we formalize below, is affirmative: any SSR system with noise admits an exact \emph{canonical representation} over a uniform prior $q_0 = 1/N$, with an effective driving function $\lambda_0(x)$ that encodes the entirety of the original structure.
	
	\subsection{Continuous regime}
	
	\begin{proposition}[Continuous dynamical equivalence]
		\label{prop:cont}
		Let $\{q(x),\lambda(x)\}$ be a general SSR system defined by Eqs.~\eqref{eq:prior_q}--\eqref{eq:cdf_g} and~\eqref{eq:px_exact}--\eqref{eq:px_capture}, and let $\{q_0,\lambda_0(x)\}$ be the canonical system~\eqref{eq:canonico_def_cont}--\eqref{eq:sol_canonico}.
		Then there exists a unique (up to the stated boundary condition)   function $\lambda_0(x):(1,N]\to\mathbb{R}_{\ge 0}$,
		\begin{equation}
			\lambda_0(x) = x\,\lambda(x)\,\frac{q(x)}{g(x)} - x\,\frac{d}{dx}\ln q(x),
			\label{eq:lambda0_transform}
		\end{equation}
		such that, under the boundary condition $p_{\lambda_0,q_0}(1)=p_{\lambda,q}(1)$,
		\begin{equation}
			p_{\lambda_0,q_0}(x) = p_{\lambda,q}(x), \quad \forall\,x\in(0,N].
		\end{equation}
	\end{proposition}
	
	Proposition~\ref{prop:cont} formalizes an observation implicit in the formalism of Ref.~\cite{corominas4} (where the relationship between driving functions under different priors appeared as a particular case of the direct problem), and highlights that its content is actually a structural principle of equivalence.
	
	\begin{proof}
		The proof operates on the transition zone $(1,N]$.
		Rewriting 
		Eq.~\eqref{eq:lambda0_transform}, we have: 
		\begin{equation}
			\frac{\lambda_0(y)}{y} = \lambda(y)\,\frac{q(y)}{g(y)} - \frac{d}{dy}\ln q(y).
		\end{equation}
		Integrating both sides from $1$ to $x$:
		\begin{equation}
		\label{eq:teo1}
			-\int_1^x \frac{\lambda_0(y)}{y}\,dy
			= -\int_1^x \lambda(y)\,\frac{q(y)}{g(y)}\,dy + \ln\frac{q(x)}{q(1)}\,.
		\end{equation}
		Substituting $\lambda_0(x)$ 
		given by Eq.~(\ref{eq:lambda0_transform})
		in Eq.~(\ref{eq:teo1}),  
		then 
		into the canonical solution~\eqref{eq:sol_canonico} and exponentiating, with the boundary condition $p_{\lambda_0,q_0}(1)=p_{\lambda,q}(1)$ leads to:
		\begin{equation}
			\begin{aligned}
			p_{\lambda_0,q_0}(x)
			&= \frac{p_{\lambda,q}(1)}{q(1)}\,q(x)
			\exp\!\left[-\int_1^x \lambda(y)\frac{q(y)}{g(y)}\,dy\right] \\
			&= p_{\lambda,q}(x).
			\end{aligned}
		\end{equation}
		where the last equality follows directly from Eq.~\eqref{eq:px_exact}.
		
		In the capture zone $(0,1]$, both systems have $\lambda=0(x)$, and the solutions are $p_{\lambda,q}(x)=q(x)/Z_{\lambda,q}$ and $p_{\lambda_0,q_0}(x)=q_0(x)/Z_{\lambda_0,q_0}$.
		The shared boundary condition imposes $f(1)/Z_{\lambda,q}=(1/N)/Z_{\lambda_0,q_0}$, which uniquely determines the two normalization constants; with them, the two solutions coincide in $(0,1]$, completing the equivalence throughout $\Omega_N$.
	\end{proof}
	
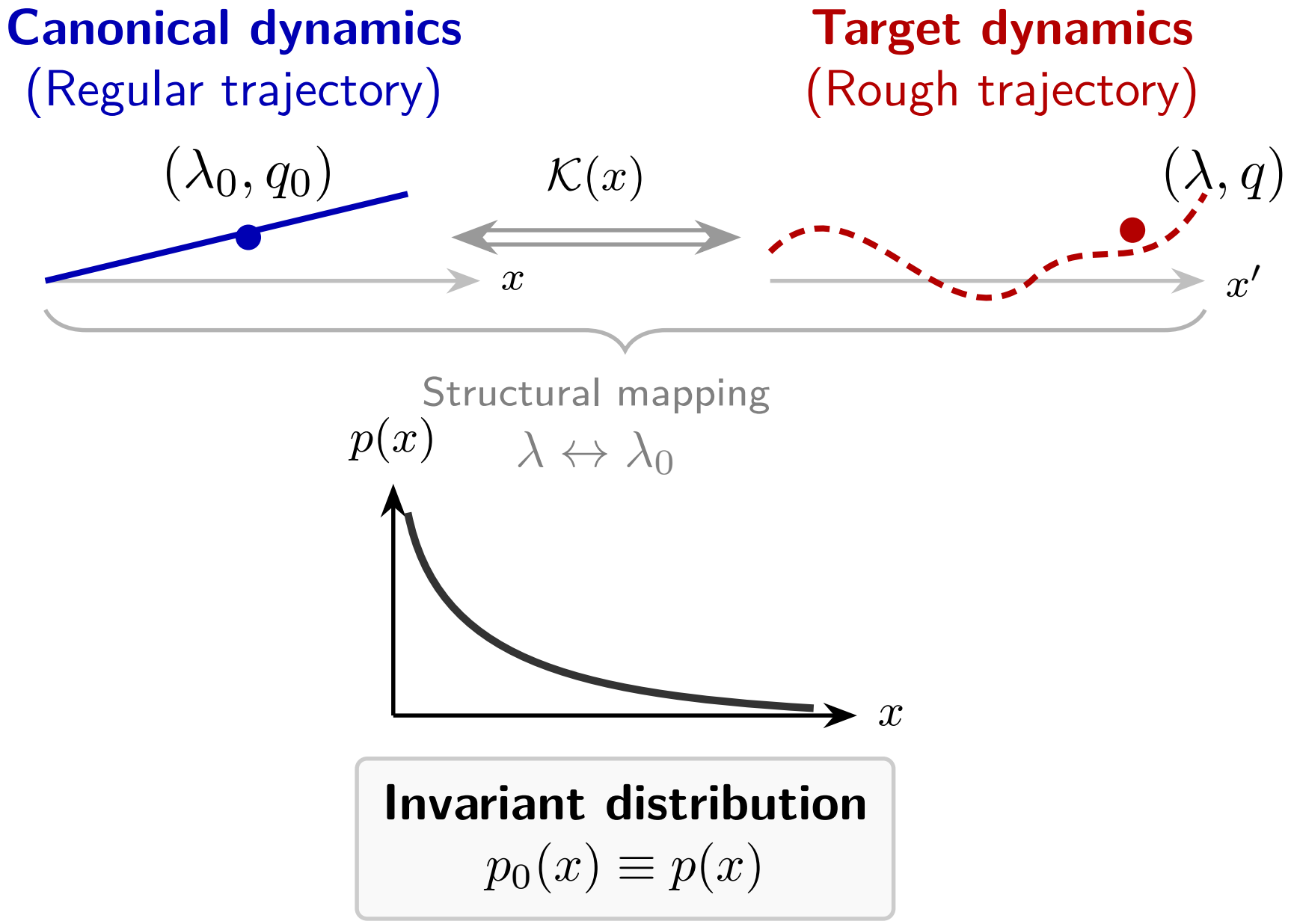
\begin{figure}[!t]
		\centering
		\resizebox{0.75\textwidth}{!}{
			\begin{tikzpicture}[
				node distance=2cm, >=Stealth, thick,
				canonical/.style={blue!70!black, line width=1.2pt},
				target/.style={red!70!black, line width=1.2pt, dash pattern=on 3pt off 2pt},
				label_style/.style={font=\small\sffamily, align=center}
				]
				\draw[->, gray!50] (-4,3) -- (-1,3) node[right, black] {\scriptsize $x$};
				\draw[canonical] (-4,3.0) -- (-1.5,3.6);
				\fill[blue!70!black] (-2.6,3.3) circle (2.5pt) node[above=3pt, black] {$(\lambda_0,q_0)$};
				\node[label_style, blue!70!black] at (-2.7,4.5) {\textbf{Canonical dynamics}\\ (Regular trajectory)};
				\draw[->, gray!50] (1,3) -- (4,3) node[right, black] {\scriptsize $x'$};
				\draw[target] (1,3.2) .. controls (1.6,3.8) and (2.2,2.5) .. (2.8,3.0) .. controls (3.2,3.4) and (3.6,2.9) .. (4,3.6);
				\fill[red!70!black] (3.5,3.35) circle (2.5pt) node[above right=2pt, black] {$(\lambda,q)$};
				\node[label_style, red!70!black] at (2.6,4.5) {\textbf{Target dynamics}\\ (Rough trajectory)};
				\draw[<->, double, double distance=2pt, gray!80] (-1.2,3.3) -- (0.8,3.3) node[midway, above=3pt, black] {\footnotesize $\mathcal{K}(x)$};
				\node[label_style, gray] at (-0.2,2) {\scriptsize Structural mapping\\ $\lambda \leftrightarrow \lambda_0$};
				\begin{scope}[shift={(0,0)}]
					\draw[->] (-1.6,0) -- (1.6,0) node[right] {\footnotesize $x$};
					\draw[->] (-1.6,0) -- (-1.6,1.6) node[above] {\footnotesize $p(x)$};
					\draw[line width=1.5pt, black!80] (-1.5,1.4) .. controls (-1.3,0.4) and (-0.4,0.15) .. (1.3,0.05);
					\node[label_style, inner sep=5pt, draw=black!20, fill=gray!5, rounded corners=2pt] at (0,-0.85) {\textbf{Invariant distribution}\\ $p_0(x)\equiv p(x)$};
				\end{scope}
				\draw[decorate, decoration={brace, amplitude=8pt, mirror}, gray!60] (-4,2.8) -- (4,2.8);
			\end{tikzpicture}
		}
		\caption{Invariance of the stationary distribution $p(x)$ under functional transformations between the original (rough) space and the canonical (regular) space.}
		\label{fig:invarianza}
	\end{figure}

	The proposition implies that \emph{any} SSR stationary distribution admits the universal representation:
	\begin{equation}
		p_{\lambda,q}(x) = p_{\lambda_0,q_0}(1)\,\exp\!\left[-\int_1^x \frac{\lambda_0(y)}{y}\,dy\right].
		\label{eq:universal_form}
	\end{equation}
	It is important to note that Eq.~\eqref{eq:universal_form} has the same functional form as Eq.~\eqref{eq:sol_canonico}, but its interpretation changes: here it is not the solution of a particular system with a uniform prior, but the \emph{universal representation} of any SSR system, where all the structural complexity of the original prior $q(x)$ is absorbed into the function $\lambda_0(x)$.
	Fig.~\ref{fig:invarianza} schematically illustrates this invariance.

	\subsection{Factorization of the driving law}
	
	The inverse of Eq.~\eqref{eq:lambda0_transform} admits a natural decomposition that separates geometry and dynamics:
	\begin{equation}
		\lambda(x) = \mathcal{K}(x)\cdot\mathcal{M}(\lambda_0,x),
	\end{equation}
	where the \emph{structural kernel}
	\begin{equation}
		\mathcal{K}(x) = \frac{g(x)}{x\,q(x)}
	\end{equation}
	encodes the geometry of the prior measure, and the \emph{modulation factor}
	\begin{equation}
		\mathcal{M}(\lambda_0,x) = \lambda_0(x) + x\,\frac{d\ln q(x)}{dx}
	\end{equation}
	integrates the basal dynamics $\lambda_0$ with the logarithmic gradient of the prior.
	
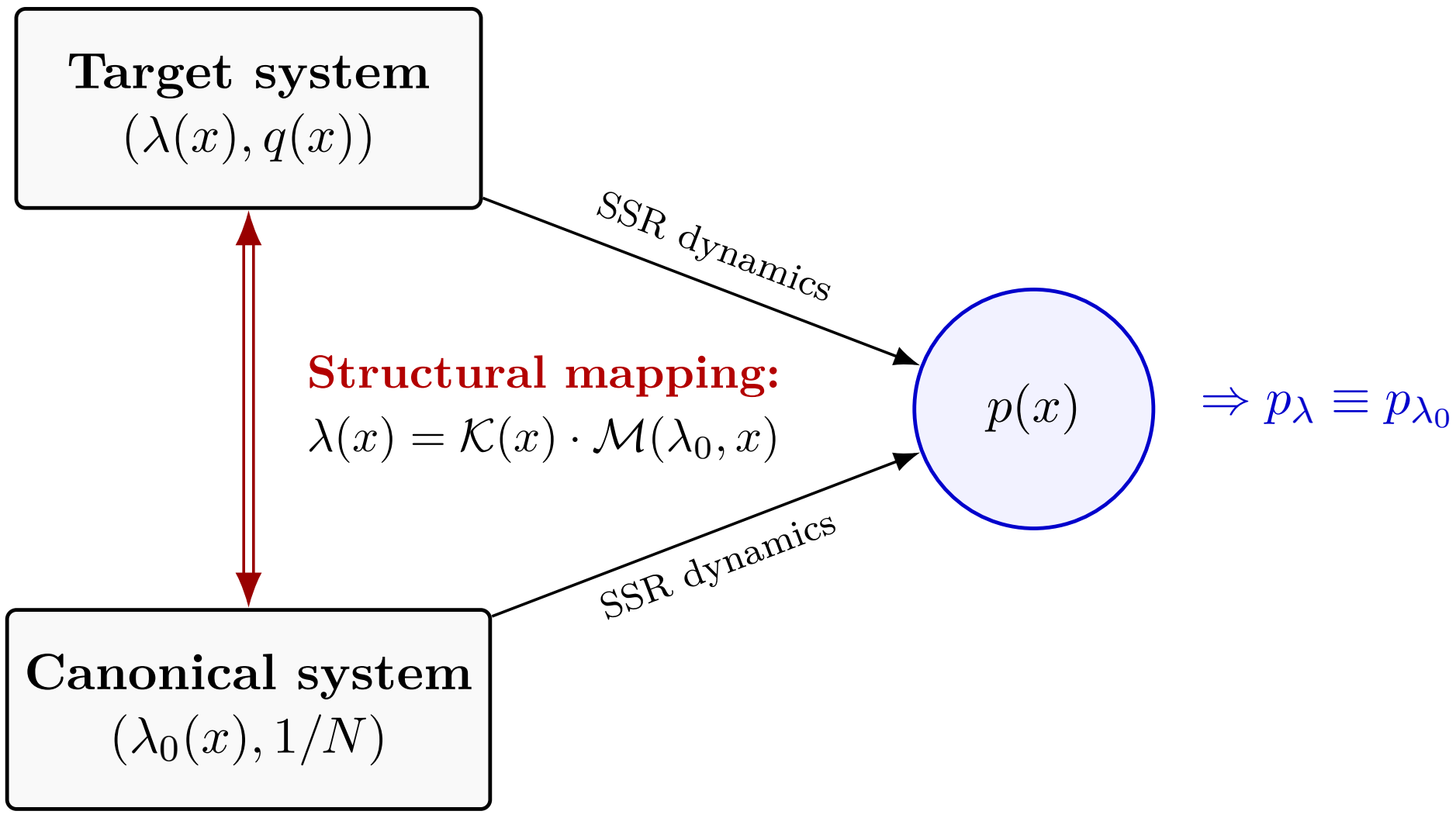
\begin{figure}[!t]
		\centering
		\resizebox{0.8\textwidth}{!}{
			\begin{tikzpicture}[
				node distance=3cm and 5cm, auto, >=Latex, semithick,
				state/.style={rectangle, draw=black, thick, fill=gray!5, minimum height=1.5cm, minimum width=3.5cm, align=center, rounded corners=2pt},
				result/.style={circle, draw=blue!80!black, thick, fill=blue!5, minimum size=1.8cm, align=center}
				]
				\node[state] (General) {\textbf{Target system}\\ $(\lambda(x), q(x))$};
				\node[state, below=of General] (Uniforme) {\textbf{Canonical system}\\ $(\lambda_0(x), 1/N)$};
				\node[result, right=of $(General)!0.5!(Uniforme)$] (Salida) {$p(x)$};
				\draw[<->, double, double distance=1.5pt, draw=red!60!black] (General) -- node[right, text width=5.5cm, align=left, xshift=0.3cm] {
					\small \textcolor{red!70!black}{\textbf{Structural mapping:}}\\ $\lambda(x) = \mathcal{K}(x) \cdot \mathcal{M}(\lambda_0, x)$
				} (Uniforme);
				\draw[->] (General) -- node[above, sloped] {\scriptsize SSR dynamics} (Salida);
				\draw[->] (Uniforme) -- node[below, sloped] {\scriptsize SSR dynamics} (Salida);
				\node[right=0.2cm of Salida, text=blue!80!black] {$\Rightarrow p_{\lambda} \equiv p_{\lambda_0}$};
			\end{tikzpicture}
		}
		\caption{Structural mapping through the kernel $\mathcal{K}(x)$. Two SSR systems with different $\{q(x),\lambda(x)\}$ 
		have the same stationary distribution $p(x)$. 
		The canonical system provides the simplest representation for the stationary distribution.}
		\label{fig:mapeo}
	\end{figure}

	For the power-law prior $q(x)=x^\mu$ ($x>1$, with $q(x)=1$ for $x\le 1$), $g(x)=(\mu+x^{\mu+1})/(\mu+1)$ and $x\,d\ln q/dx=\mu=\text{const}$ are obtained, and the kernel adopts the form $\mathcal{K}_p(x)=(\mu+1)^{-1}(\mu/x^{\mu+1}+1)$, with $\mathcal{K}_p(1)=1$.
	The complete transformation is then read as $\lambda(x)=\mathcal{K}_p(x)\cdot[\mu+\lambda_0(x)]$: since $\mu$ enters additively, \emph{the statistical family of $p(x)$ is preserved}, although the parameters are shifted.
	Table~\ref{tab:basal} compiles the basal dynamics and the modulation factors for seven families under this prior.
	Fig.~\ref{fig:mapeo} schematically synthesizes this mapping.
	
	\begin{table}[!t]
		\centering
		\footnotesize
		\caption{Basal dynamics $\lambda_0(x)$ and modulation factors $\mathcal{M}(x)=\mu+\lambda_0(x)$ under a power-law prior ($q(x)=x^\mu$), with $u=x/N$.}
		\label{tab:basal}
		\scriptsize
		\begin{tabular}{@{}lll@{}}
			\toprule
			Target $p(x)$ & $\lambda_0(u)$ & $\mathcal{M}(u)$ \\
			\midrule
			Power law & $\alpha$ & $\mu+\alpha$ \\[3pt]
			Exponential & $\beta u$ & $\mu+\beta u$ \\[3pt]
			Power law+cutoff & $\alpha+\beta u$ & $\mu+\alpha+\beta u$ \\[3pt]
			Gamma & $1{-}\alpha{+}\beta u$ & $\mu{+}1{-}\alpha{+}\beta u$ \\[3pt]
			Stretched exp.\ & $\beta u^\alpha$ & $\mu+\beta u^\alpha$ \\[3pt]
			Weibull & $1{-}\alpha{+}\alpha(\beta u)^\alpha$ & $\mu{+}1{-}\alpha{+}\alpha(\beta u)^\alpha$ \\[3pt]
			Tsallis--Pareto & $\frac{\beta u}{1{-}\beta u(1{-}Q)}$ & $\mu+\frac{\beta u}{1{-}\beta u(1{-}Q)}$ \\
			\bottomrule
		\end{tabular}
	\end{table}
	
	\subsection{Discrete regime}
	
	The discrete counterpart of the equivalence principle constitutes another original contribution of this work.\\

	\begin{proposition}[Discrete dynamic equivalence]
		\label{prop:disc}
		For any system $\{q_k,\lambda_k\}$, the sequence
		\begin{equation}
			\lambda_0^k = -(k{-}1) + (k{-}1)\frac{q_{k-1}}{q_k}\!\left(1+\lambda_k\,\frac{q_k}{g(k{-}1)}\right),\quad k\ge 2,
			\label{eq:lambda0_discrete_transform}
		\end{equation}
		satisfies $p_{\lambda_0,q_0}(k)=p_{\lambda,q}(k)$ for all $k$, under the condition $p_{\lambda_0,q_0}(1)=p_{\lambda,q}(1)$.
	\end{proposition}
	
	\begin{proof}
		Rewriting~\eqref{eq:lambda0_discrete_transform}: $1+\lambda_0^j/(j{-}1)=(q_{j-1}/q_j)(1+\lambda_j\,q_j/g(j{-}1))$.
		Taking logarithms and summing from $j=2$ to $k$ in the canonical solution~\eqref{eq:sol_canonico_disc}, the left side generates the canonical exponent and the right side separates into a telescoping sum $\ln(q_k/q_1)$ plus the exponent of the original system.
		By exponentiating and imposing the boundary condition, $p_{\lambda,q}(k)$ is recovered.
	\end{proof}
	
	Table~\ref{tab:comparison_cont_disc} synthesizes the key elements of the two propositions, evidencing the structural parallelism: the continuous kernel $g(x)/[x\,q(x)]$ is discretized as $g(k{-}1)/q_k$, and the logarithmic gradient $x\,d\ln q/dx$ becomes the ratio $q_k/q_{k-1}$.
	
	\begin{table}[!t]
		\centering
		\caption{Key elements of Propositions~\ref{prop:cont} and~\ref{prop:disc}.}
		\label{tab:comparison_cont_disc}
		\setlength{\tabcolsep}{2.5pt}
		\renewcommand{\arraystretch}{1.45}
		\scriptsize
		\resizebox{\columnwidth}{!}{%
		\begin{tabular}{@{}lll@{}}
			\toprule
			Element & Continuous & Discrete \\
			\midrule
			Canon.\ syst.\ 
			& $q_0{=}\tfrac{1}{N}$,\; $g_0{=}\tfrac{x}{N}$
			& $q^k_0{=}\tfrac{1}{N}$,\; $g^k_0{=}\tfrac{k}{N}$ \\[4pt]
			Stat.\ dist.\ 
			& $p(1)\exp\!\Bigl({-}\!\int_1^x \frac{\lambda_0}{y}\,dy\Bigr)$
			& $p(1)\exp\!\Bigl({-}\!\sum_{j=2}^k \ln\!\bigl(1{+}\frac{\lambda_0^j}{j-1}\bigr)\Bigr)$ \\[6pt]
			$\lambda{\mapsto}\lambda_0$
			& $\lambda_0 = x\lambda\frac{q}{g} - x\frac{d\ln q}{dx}$
			& $\lambda_0^k = {-}(k{-}1) + (k{-}1)\frac{q_{k-1}}{q_k}\bigl(1{+}\lambda_k\frac{q_k}{g_{k-1}}\bigr)$ \\[4pt]
			Kernel $\mathcal{K}$
			& $\dfrac{g(x)}{x\,q(x)}$
			& $\dfrac{g(k{-}1)}{q_k}$ \\[6pt]
			Modulator $\mathcal{M}$
			& $\lambda_0 + x\,\dfrac{d\ln q}{dx}$
			& $\dfrac{q_k}{q_{k-1}}\!\bigl(1{+}\frac{\lambda_0^k}{k-1}\bigr) - 1$ \\[2pt]
			\bottomrule
		\end{tabular}%
		}
	\end{table}
	
	\subsection{Numerical verification of the dynamic equivalence}
	
\begin{figure}[!t]
		\centering
		\safeincludegraphics[width=0.95\textwidth, height=0.32\textheight, keepaspectratio]{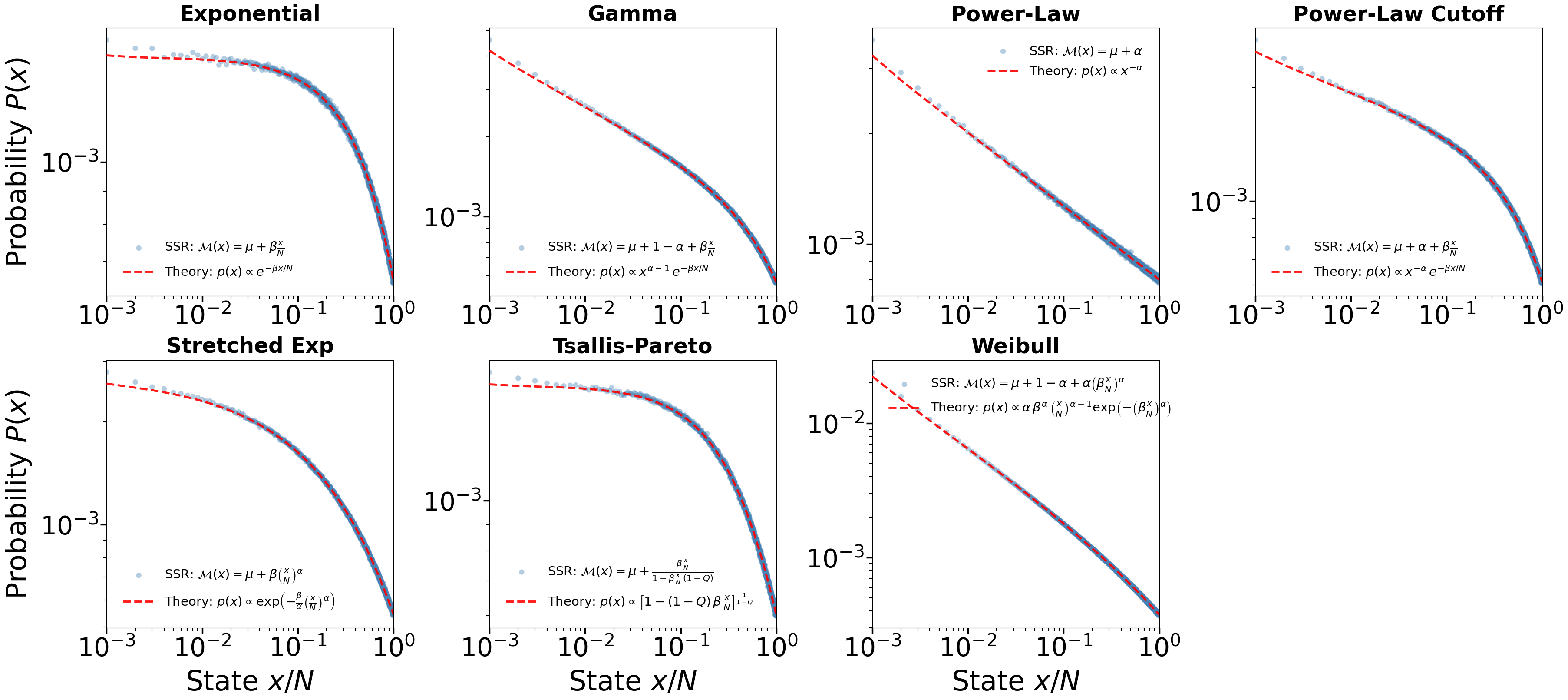}
		\caption{Numerical verification of the continuous dynamic equivalence with $N=1\,000$ states and a power-law prior ($\mu=0.1$). Blue dots: Monte Carlo simulation ($R=10^7$ restarts); dashed red line: theoretical prediction (Eq.~\eqref{eq:px_exact}) for seven statistical families.}
		\label{fig:propuesta_N1000}
	\end{figure}

	Monte Carlo simulations  
	show numerical examples of 
	both propositions.
	For the continuous regime, 
	Fig.~\ref{fig:propuesta_N1000} 
	shows the results for $N = 10^3$ with a power-law prior ($\mu=0.1$) and $R=10^7$ restarts.
	Each panel compares the empirical distribution against the theoretical prediction for seven statistical families, confirming the agreement across the entire domain.
	
\begin{figure}[!t]
		\centering
		\safeincludegraphics[width=\columnwidth]{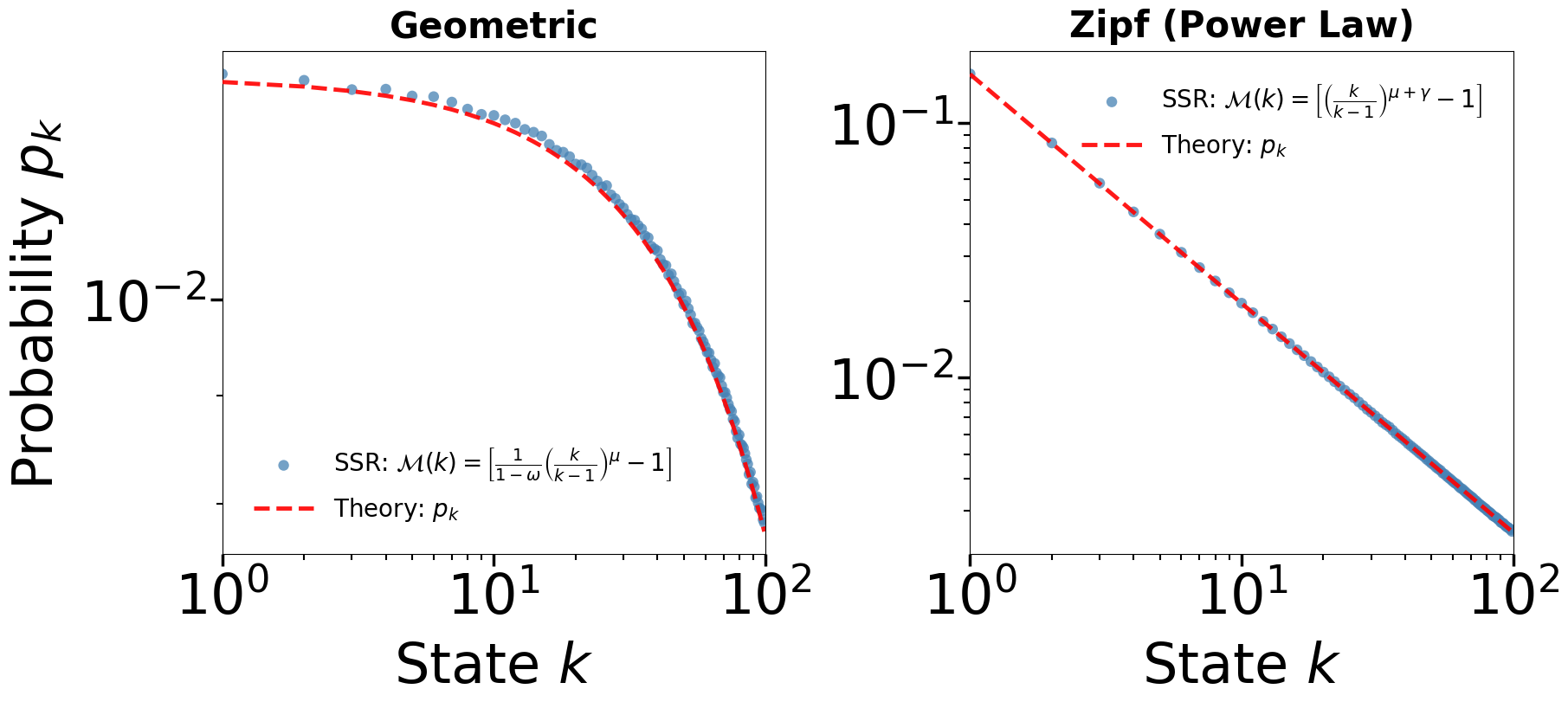}
		\caption{Numerical verification of the discrete dynamic equivalence with $N=100$ states and a power-law prior ($\mu=0.1$). Geometric ($\omega=0.005$) and Zipf ($\gamma=0.9$) families. Blue dots: simulation ($R=10^7$); dashed red line: theoretical prediction.}
		\label{fig:discreto_N100}
	\end{figure}

	For the discrete case, with $\mu=0.1$, $N=100$, and $R=10^7$, the geometric ($\omega=0.005$) and Zipf ($\gamma=0.9$) distributions are shown in Fig.~\ref{fig:discreto_N100}.
	
	\section{Non-parametric reconstruction of the driving law}
	\label{sec:reconstruction}
	
	The equivalence principle reduces the complete characterization of an SSR system to the estimation of a single function: $\lambda_0(x)$.
	Given a sample of observations, the objective is to infer the underlying dynamics without assuming \emph{a priori} functional forms, closing the cycle between theory and empirical inference.
	
	\noindent
	It is assumed that the observed data come from an SSR system already represented in canonical form (uniform prior), or that they have been previously transformed to the canonical domain using Eq.~\eqref{eq:lambda0_transform}.
	The observation domain is normalized to $(0,N]$ with the capture zone in $(0,1]$, so that the estimator operates on the transient zone where $\lambda_0(x)$ is the non-trivial dynamic quantity.
	
	\subsection{KDE-based estimation of $\lambda_0(x)$}
	
	Given observations $\{x_1,\dots,x_n\}$ extracted from $p(x)$, the kernel density estimator (KDE)
	\begin{equation}
		\hat{p}(x) = \frac{1}{nh}\sum_{j=1}^n K\!\left(\frac{x-x_j}{h}\right)
	\end{equation}
	and its derivative are substituted into Eq.~\eqref{eq:lambda0_uniform}, yielding
	\begin{equation}
		\hat{\lambda}_0(x) = -\frac{x}{h}
		\frac{\sum_j K'\!\bigl(\frac{x-x_j}{h}\bigr)}{\sum_j K\!\bigl(\frac{x-x_j}{h}\bigr)}\,.
		\label{eq:lambda_hat}
	\end{equation}
	For the Gaussian kernel $K(u)=(2\pi)^{-1/2}e^{-u^2/2}$, with $K'=-uK$, the normalization cancels out, leaving
	\begin{equation}
		\hat{\lambda}_0(x) = \frac{x}{h^2}
		\frac{\sum_j (x{-}x_j)\,e^{-(x-x_j)^2/(2h^2)}}
		{\sum_j e^{-(x-x_j)^2/(2h^2)}}.
		\label{eq:lambda_hat_gaussian}
	\end{equation}
	The bandwidth $h$ is selected using Silverman's rule. 
	We note that 
	Eq. (\ref{eq:lambda_hat_gaussian}) is only valid on the transient zone 
	$(1,N]$; the estimator's domain of validity excludes the capture zone.

	\subsection{Validation cycle}
	
	To evaluate the consistency of the estimator, the numerical expression of $\hat{\lambda}_0(x)$ is substituted into the general solution of the direct problem.
	Under a uniform prior, the geometric factor $q(y)/g(y)$ reduces to $1/y$, and the linear term $y$ in the numerator of $\hat{\lambda}_0(y)$ cancels out exactly with this factor.
	Writing the kernel-weighted ratio as
	\begin{equation}
		R_h(y)=
		\frac{\sum_j(y{-}x_j)e^{-(y-x_j)^2/(2h^2)}}
		{\sum_j e^{-(y-x_j)^2/(2h^2)}},
	\end{equation}
	the reconstructed density becomes
	\begin{equation}
		\hat{p}_{\mathrm{rec}}(x)
		= \frac{1}{Z}\exp\!\left[-\frac{1}{h^2}
		\int_{x_{\min}}^x R_h(y)\,dy\right].
		\label{eq:p_rec}
	\end{equation}
	
	This closed-loop cycle (data $\to\hat\lambda_0\to\hat p_{\mathrm{rec}}\to$ comparison) is not a mere consistency check: it offers a criterion to evaluate whether observed data are compatible with SSR dynamics.
	If $\hat p_{\mathrm{rec}}$ agrees with the raw histogram but $\hat\lambda_0$ exhibits non-physical features---negative values or divergences---the SSR model might not be suitable.
	Conversely, a smooth and bounded $\hat\lambda_0$ that faithfully reproduces $p$ constitutes evidence in favor of an SSR-type dynamics.
	
\begin{figure}[!t]
		\centering
		\safeincludegraphics[width=0.8\textwidth]{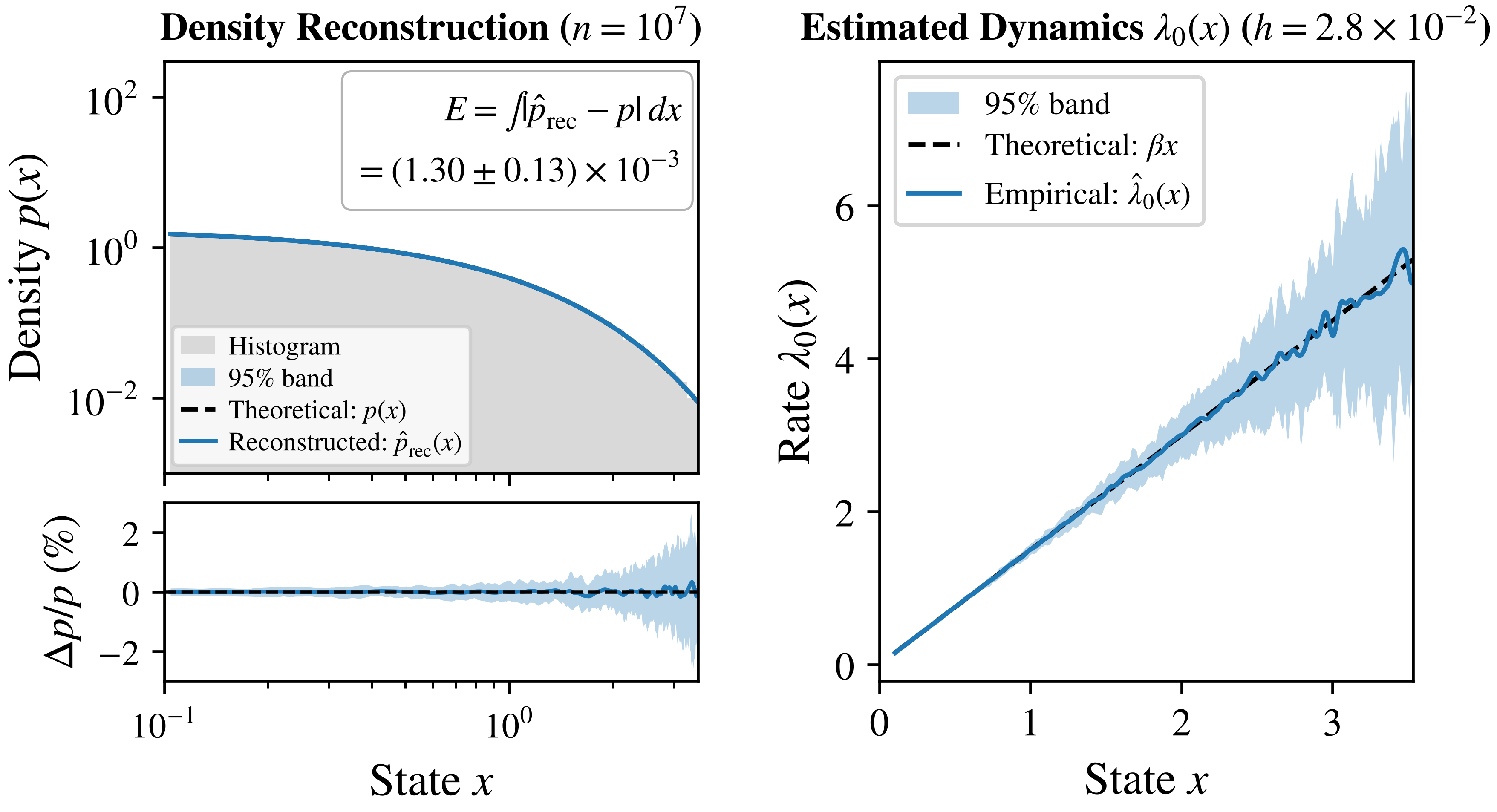}
		\caption{Numerical validation of the non-parametric SSR reconstruction method ($n=10^7$ samples per realization, $M=50$ independent realizations), evaluated on $x\in[0.1,3.53]$. \textbf{Left, top:} reconstructed density $\hat{p}_{\mathrm{rec}}(x)$ (solid blue, mean over realizations) vs.\ theoretical distribution $p(x)$ (dashed black) in log--log scale, both normalized on the plotted window. \textbf{Left, bottom:} relative deviation $(\hat{p}_{\mathrm{rec}}-p)/p$. \textbf{Right:} estimated dynamics $\hat{\lambda}_0(x)$ (solid blue, mean) vs.\ theoretical linear law $\lambda_0(x)=1.5x$ (dashed black). Shaded regions: pointwise 95\% bands. Bandwidth: Silverman's rule, $h\approx 0.028$.}
		\label{fig:kde_validation}
	\end{figure}

	Applied to an exponential distribution ($\beta=1.5$, $n=10^7$, $h\approx 0.028$), the reconstructed density reproduces the theoretical one with an $L^1$ error $E=\int|\hat p_{\mathrm{rec}}-p|\,dx=(1.30\pm0.13)\times10^{-3}$ (mean $\pm$ standard deviation over $M=50$ independent realizations; Fig.~\ref{fig:kde_validation}).
	The error is evaluated on $x\in[0.1,3.53]$, more than three bandwidths away from $x=0$, where any kernel estimator is biased by the lack of support for $x<0$. In this range the relative deviation $(\hat p_{\mathrm{rec}}-p)/p$ remains within $\pm0.4\%$ for $x\le 1$ and within $\pm2\%$ up to the 99.5th percentile of the data, the 95\% band widening only where data become scarce.
	
	\section{Outlook and open questions}
	\label{sec:outlook}
	
	This work has presented three 
	results that together form a closed loop from forward dynamics to inverse inference to canonical representation.

	The analytical solution of the discrete inverse problem (Sec.~\ref{subsec:discrete_inverse}) fills a gap in the previous literature, where only the continuous case had been solved.
	The formula $\lambda_k^0=(k{-}1)(p_{k-1}/p_k-1)$ provides a direct tool to go from an observed distribution in a finite system to its generating dynamics, without the need for continuum approximations.
	
The emergence of $\mathfrak{q}$-exponential distributions, (Sec.~\ref{subsec:tsallis}), 
	reveals a specific dynamic mechanism: when the system operates in the non-weak coupling regime, the nonlinear multiplicative structure of the product solution~\eqref{eq:pk_exact} generates algebraic tails that cannot be obtained through linearization.
	The constitutive relationship between the Tsallis index $\mathfrak{q}$ and the dynamic exponent offers a complementary route to the traditional entropic derivation of $\mathfrak{q}$-exponentials: here, they emerge as steady states of SSR processes with 
	some particular driving rates, without invoking optimization of non-extensive entropy~\cite{tsallis}.
	The possibility of a formal unification of both perspectives remains open.
	
	The principle of dynamic equivalence (Sec.~\ref{sec:equivalence}) is the conceptually broadest result.
	The factorization $\lambda=\mathcal{K}\cdot\mathcal{M}$ separates geometry from dynamics and establishes that 
	for the purposes of reproducing the stationary distribution, the prior can be absorbed into an effective $\lambda_0$; whether this equivalence extends to dynamical observables is an open question.
	This parsimony has a direct operational consequence: when modeling a complex system within the SSR framework, it is not necessary to invest effort in determining the ``correct'' prior; any choice of $q(x)$ is valid, since its structural content can be transferred algebraically to the dynamics via the transformation~\eqref{eq:lambda0_transform}.
	The canonical space $\{q_0,\lambda_0(x)\}$ provides the simplest possible representation, in which all statistical information is concentrated in a single function.
	
	From a conceptual point of view, heuristically,  the principle is reminiscent of the renormalization group philosophy: irrelevant microscopic details are absorbed into effective parameters, and families of seemingly distinct systems are grouped into equivalence classes indexed by a reduced number of observables.
	Here, the ``coarse-graining'' is not spatial but structural: the complexity of the prior $q(x)$ is projected onto a flat reference space, and $\lambda_0(x)$ plays the role of the effective coupling that labels the equivalence class.
	
	The non-parametric reconstruction methodology (Sec.~\ref{sec:reconstruction}) builds a practical bridge between theory and data.
	The closed-loop validation cycle is more than a consistency check: it offers a criterion to judge whether a dataset is compatible with an SSR dynamics.
	If the reconstructed density agrees with the raw histogram but the estimate $\hat\lambda_0$ exhibits non-physical features, the SSR model might not be suitable; conversely, a smooth and bounded $\hat\lambda_0$ constitutes evidence in favor of the underlying SSR dynamics.
	
	Several future research directions emerge from this work.
	\emph{First}, the current framework restricts $\lambda_0\in[0,1]$ preserving its interpretation as a conditional transition probability; extending the formalism to $\lambda_0>1$, where the algebraic structure of the ODE remains valid although the probabilistic interpretation is lost, could unlock new distributional families.
	\emph{Second}, the cascade generalization of SSR processes---in which each landing produces $\mu$ descendants that continue the descent independently---suggests a structural equivalence between the cascade parameter and the effective driving rate of the noisy SSR.
	\emph{Third}, from an empirical standpoint, applying the non-parametric reconstruction to linguistic corpora, seismic catalogs, or relaxation data in disordered materials would allow subjecting the SSR mechanism to direct contrasts with real data.
	\emph{Fourth}, exploring the relationship between the equivalence principle and information geometry---interpreting the transformation $\{q(x),\lambda(x)\}\mapsto\{q_0,\lambda_0(x)\}$ as a change of coordinates on a statistical manifold---could reveal geometric structures underlying the observed universality.
	
	The general message is one of structural economy: the diverse statistical laws observed in complex relaxation systems do not need to reflect an equally large diversity of generative mechanisms.
	They might be, rather, different projections of a unique and universal dynamics acting on a contracting phase space; projections that differ only in the choice of the coordinate system, not in their essential dynamic content.
	
	\section*{Acknowledgments}
		The authors thank the Centro Brasileiro de Pesquisas F\'isicas (CBPF) for institutional support. J.A.B.G.\ thanks the Conselho Nacional de Desenvolvimento Cient\'ifico e Tecnol\'ogico (CNPq) of the Brazilian government for the doctoral scholarship that made this work possible.
		E.M.F.C. aknowledges Conselho Nacional de Desenvolvimento Cient\'{\i}fico e Tecnol\'ogico (CNPq) and Funda\c{c}\~ao Carlos Chagas Filho de Amparo \`a Pesquisa do Estado do Rio de Janeiro (FAPERJ) for financial support.

	\appendix
	
	\section{Solution of the pure SSR}
	\label{app:puros}
	
	\paragraph{Discrete case.}
	Writing the master equation~\eqref{eq:master} for $k$ and for $k{+}1$, and using $g(k)=g(k{-}1)+q_k$, after direct manipulation one obtains
	\[
	\frac{p(k)g(k)}{q_k}=\frac{p(k{+}1)g(k{+}1)}{q_{k+1}}=\mathrm{const.},
	\]
	evaluating at $k=1$ (where $g(1)=q_1$) fixes the constant to $p(1)$, yielding the solution~\eqref{eq:pure_ssr_disc}.
	
	\paragraph{Continuous case.}
	The ODE~\eqref{eq:ode_puro} is integrated directly:
	\[
	\ln p(x)=\ln q(x)-\ln g(x)+C,
	\]
	from which $p(x)=e^C q(x)/g(x)$, which is identified with Eq.~\eqref{eq:pure_ssr_cont} after defining $Z^{-1}=e^C$.
	
	\section{Case-by-case derivations of the continuous inverse problem}
	\label{app:continuous}
	
	The general procedure is as follows. Given a target distribution $p(x)$ in the domain $(1,N]$ under a uniform prior $q_0=1/N$, the driving function is calculated from Eq.~\eqref{eq:lambda0_uniform}, $\lambda_0(x)=-x\,d\ln p(x)/dx$. Each result is verified by substituting $\lambda_0(x)$ into the direct solution~\eqref{eq:px_exact}. All conditions for $\lambda_0(x)\in[0,1]$ are expressed under the normalization $u=x/N\in(1/N,1]$, which makes the restrictions independent of $N$.
	
	\paragraph{Power law.}
	For $p(x)\propto x^{-\alpha}$, $\lambda_0=\alpha$ (constant).
	Verification: $\int_1^x\alpha/y\,dy=\alpha\ln x$, recovering $x^{-\alpha}$.
	The restriction $\lambda_0\leq 1$ requires $\alpha\leq 1$.
	
	\paragraph{Exponential.}
	For $p(x)\propto e^{-\beta x}$, $\lambda_0(x)=\beta x$.
	Verification: $\int_1^x\beta\,dy=\beta(x-1)$, recovering $e^{-\beta(x-1)}\propto e^{-\beta x}$.
	In normalized variable $u=x/N$: $\beta\leq 1$.
	
	\paragraph{Power law with exponential cutoff.}
	For $p(x)\propto x^{-\alpha}e^{-\beta x}$, $\lambda_0(x)=\alpha+\beta x$.
	At $u=x/N=1$: $\alpha+\beta\leq 1$, requiring $0<\alpha<1$ and $\beta\leq 1-\alpha$.
	
	\paragraph{Gamma.}
	For $p(x)\propto x^{\alpha-1}e^{-\beta x}$ with $\alpha>0$, $\lambda_0(x)=1-\alpha+\beta x$.
	For $\alpha\leq 1$: $\beta\leq\alpha/N$. For $\alpha>1$: $\beta\geq\alpha-1$ and $\beta\leq\alpha/N$, requiring $N<\alpha/(\alpha-1)$ for the interval to be non-empty.
	
	\paragraph{Stretched exponential.}
	For $p(x)\propto\exp[-(\beta/\alpha)x^\alpha]$ with $\alpha>0$, $\lambda_0(x)=\beta x^\alpha$.
	The maximum at $x=N$ imposes $\beta N^\alpha\leq 1$, or $\beta\leq 1$ in normalized variable.
	
	\paragraph{Weibull.}
	For $p(x)\propto x^{\alpha-1}e^{-(\beta x)^\alpha}$, $\lambda_0(x)=1-\alpha+\alpha(\beta x)^\alpha$.
	For $\alpha\leq 1$: $\beta\leq 1/N$. For $\alpha>1$: $\beta\geq(1-1/\alpha)^{1/\alpha}$ and $\beta\leq 1/N$, requiring $N\leq[\alpha/(\alpha-1)]^{1/\alpha}$.
	
	\paragraph{Tsallis--Pareto.}
	For $p(x)\propto[1-(1-Q)\beta x]^{1/(1-Q)}$, $\lambda_0(x)=\beta x/[1-\beta x(1-Q)]$.
	For $Q<2$: $\beta\leq 1/[N(2-Q)]$. For $Q\geq 2$: no upper bound on $\beta$.

	\section{Derivations of the discrete inverse problem}
	\label{app:discrete}
	
	The starting point is Eq.~\eqref{eq:lambda0_discrete}, $\lambda_0^k=(k-1)(p_{k-1}/p_k-1)$, under a uniform prior $q_0^k=1/N$. Each result is verified by substituting it into the product solution~\eqref{eq:pk_exact}.
	
	\paragraph{Scaled Bernoulli ($N=2$).}
	The distribution is $p(1)=1-\omega$, $p(2)=\omega$ over $\{1,2\}$. One obtains
	\[
	\lambda_0^2 = 1\cdot\!\left(\frac{1-\omega}{\omega}-1\right) = \frac{1-2\omega}{\omega}\,.
	\]
	The restriction $\lambda_0^2\in[0,1]$ requires $\omega\in[1/3,1/2]$. The boundary $\omega=1/2$ gives $\lambda_0^2=0$ (pure noise, symmetric case); $\omega=1/3$ gives $\lambda_0^2=1$ (pure SSR, maximum asymmetry).
	The scaled Bernoulli is defined only for $N=2$; for $N>2$, the intermediate states have $p(k)=0$, generating logarithmic singularities.
	
	\paragraph{Geometric.}
	The distribution $p(k)=(1-\omega)^{k-1}\omega$ satisfies $p_{k-1}/p_k=1/(1-\omega)$, independently of $k$. Therefore $\lambda_0^k=(k-1)\omega/(1-\omega)$.
	At $k=N$, $\omega\leq 1/N$ is required, which makes the decay parameter tend to zero as $N\to\infty$.
	The reparameterization $\omega=\theta/N$ with $\theta\in(0,1]$ gives
	\[
	\lambda_0^k = \frac{(k-1)\theta}{N-\theta}\,,
	\]
	with $\lambda_0^N\to\theta$ as $N\to\infty$, recovering expressiveness independent of $N$.
	
	\paragraph{Zipf (discrete power law).}
	The distribution $p(k)=k^{-\gamma}/H_{N,\gamma}$ satisfies $p_{k-1}/p_k=(1+1/(k-1))^\gamma$, so
	\[
	\lambda_0^k=(k-1)\left[\left(1+\frac{1}{k-1}\right)^{\gamma}-1\right].
	\]
	For $k\gg 1$, $\lambda_0^k\approx\gamma$. The condition $\gamma\leq 1$ guarantees $\lambda_0^k\leq 1$ throughout the space.
	This case connects directly with the $q$-exponential regime (Sec.~\ref{subsec:tsallis}): Zipf is the $q=2$ member of the $q$-exponential family, corresponding to $r=\gamma=1$.
	
	\section{Structural kernel for the power-law prior}
	\label{app:kernel}
	
	The piecewise prior $q(x)=1$ for $x\in(0,1]$ and $q(x)=x^\mu$ for $x\in(1,N]$, with $\mu>-1$, gives the cumulative
	\[
	g(x) = \begin{cases} x & x\in(0,1],\\ \dfrac{\mu+x^{\mu+1}}{\mu+1} & x\in(1,N],\end{cases}
	\]
	continuous at $x=1$ ($g(1^\pm)=1$).
	
	The structural kernel for $x\in(1,N]$ is
	\[
	\mathcal{K}_p(x) = \frac{g(x)}{x\,q(x)}
	= \frac{1}{\mu+1}\!\left(\frac{\mu}{x^{\mu+1}}+1\right),
	\]
	with $\mathcal{K}_p(1)=1$. The logarithmic gradient $x\,d\ln q/dx=\mu$ is independent of the state, and the complete transformation reads $\lambda(x)=\mathcal{K}_p(x)[\mu+\lambda_0(x)]$.
	
	In the discrete case, the normalized prior $q_k=k^\mu/Z_N(\mu)$ with $Z_N(\mu)=\sum_{j=1}^N j^\mu$ produces the kernel
	\[
	\mathcal{K}_{\mathrm{pow}}(k) = \frac{g(k{-}1)}{q_k} = \frac{\sum_{j=1}^{k-1}j^\mu}{k^\mu}\,.
	\]
	For the Zipf target, the substitution simplifies to
	\[
	\lambda_k = \mathcal{K}_{\mathrm{pow}}(k)\!\left[\left(\frac{k}{k-1}\right)^{\mu+\gamma}-1\right],
	\]
	confirming the additivity $\mu+\gamma$ of the structural and dynamic exponents in the logarithmic gradient space.
	
	\small
	
	
	
	\end{document}